\documentclass[conference,compsoc]{IEEEtran}

\usepackage{enumitem}
\setlist[itemize]{noitemsep, topsep=0pt}
\usepackage{listings}

\usepackage[disable]{todonotes}

\usepackage{graphicx}

\usepackage{amsmath}
\usepackage{amssymb} 
\usepackage{wasysym} 
\usepackage{bm}

\usepackage{booktabs}
\usepackage{tabularx}
\usepackage{array}
\usepackage{multirow}
\usepackage{longtable}
\usepackage{makecell}
\usepackage{adjustbox}
\usepackage{lscape}
\usepackage{calc} 

\usepackage[table,xcdraw,dvipsnames]{xcolor} 
\usepackage{fancyvrb}
\usepackage{pifont}
\usepackage{mdframed}
\usepackage{tikz}
\usepackage[most]{tcolorbox}
\usepackage{textcomp}

\usepackage{xspace}
\usepackage{url}
\usepackage{siunitx}

\usepackage{stfloats}
\usepackage{float}
\usepackage{placeins}

\usepackage{algorithm}
\usepackage{algpseudocode} 

\usepackage{cite}
\usepackage[sort&compress, numbers]{natbib}

\usepackage{caption}
\usepackage{subcaption}

\usepackage[colorlinks=true,linkcolor=blue,breaklinks=True,citecolor=brown,urlcolor=blue]{hyperref}

\definecolor{lightgray}{gray}{0.92}
\definecolor{borderblack}{rgb}{0,0,0}

\lstdefinelanguage{SignatureRule}{
    sensitive=true,
    alsoletter={.},
    morekeywords={
        alert, msg, flow, tcp.flags, dsize,
        content, window, tos, offset, depth,
        track, count, seconds, sid
    },
    morecomment=[l]{//}
}

\lstdefinestyle{sigCompact}{
    language=SignatureRule,
    basicstyle=\ttfamily\scriptsize,
    keywordstyle=\color{blue!55!black}\bfseries,
    commentstyle=\color{gray}\itshape,
    backgroundcolor=\color{black!2},
    frame=single,
    rulecolor=\color{black!20},
    framerule=0.3pt,
    framesep=3pt,
    columns=fixed,
    keepspaces=true,
    showspaces=false,
    showstringspaces=false,
    tabsize=2,
    numbers=left,
    numberstyle=\ttfamily\tiny\color{gray},
    numbersep=6pt,
    stepnumber=1,
    firstnumber=1,
    numberblanklines=true,
    xleftmargin=26pt,
    framexleftmargin=22pt,
    breaklines=true,
    breakatwhitespace=true,
    breakindent=1em,
    aboveskip=2pt,
    belowskip=2pt,
    xrightmargin=0pt
}

\newcommand{\fabio}[1]{\todo[inline,color=yellow]{\small Fabio: #1}}

\newcommand{\xinfan}[1]{\todo[inline]{\small Xin Fan: #1}}

\newcommand{\takeaway}[1]{{\color{Periwinkle}#1}}

\definecolor{charval}{HTML}{FFE4CF}
\definecolor{posenc}{HTML}{D4E4F3}

\providecommand{\qstat}[3]{\makecell{$#1$\\{\scriptsize$[#2,#3]$}}}
\providecommand{\qbest}[3]{\makecell{$\mathbf{#1}$\\{\scriptsize$[#2,#3]$}}}

\newcommand{\csq}[1]{\textcolor{#1}{\rule{1.2ex}{1.2ex}}}

\DeclareRobustCommand{\fullcirclednum}[1]{%
  \tikz[baseline=(char.base)]{
    \node[shape=circle,draw,inner sep=0.5pt,fill=black,text=white] (char) {\sffamily\footnotesize #1};
  }\xspace
}

\newcommand{\projectTitle}{\textsc{QuickSign}\xspace}

\newcolumntype{C}[1]{>{\centering\arraybackslash}p{#1}}
\renewcommand{\arraystretch}{1.15}
\newcommand{\textbox}[1]{
    \noindent\fbox{%
        \parbox{0.97\columnwidth}{%
            {#1}
        }%
    }
}

\def\Snospace~{\S{}}

\begin{document}

\title{\projectTitle: Translating Network Intrusion Detection Models into Signature Rules}

\author{
    \IEEEauthorblockN{Xin Fan Guo$^{\dagger  \ddagger}$, Giovanni Apruzzese$^{\star}$,\\Lorenzo Cavallaro$^{\ddagger}$, Sergio Maffeis$^{\dagger}$, Fabio Pierazzi$^{\ddagger}$}
    \IEEEauthorblockA{$^{\dagger}$Imperial College London, 
    $^{\star}$Reykjavik University,
    $^{\ddagger}$University College London
    }
}

  \maketitle

\begin{abstract}
    Neural Networks (NNs) are state-of-the-art in Network Intrusion Detection Systems (NIDSs). However, their deployment is complex. Their output is a classification decision, which is ill-suited for being consumed by human analysts, who understand and trust better signature rules. In this work, we address this limitation and \textit{operationalize} NNs for network intrusion detection. To this end, we propose QuickSign, a foundational framework that translates the output of NN-based detectors into rules that can be integrated in signature-based NIDSs. At a high-level, QuickSign takes a teacher NN trained to detect network attacks as input, and yields another NN that, after processing a given packet-capture trace, produces rules that match the (opaque) decisions of the teacher NN. In addition, the rules produced by QuickSign are, by design, expressed in a format that security operators are accustomed to, and hence intrinsically facilitate triaging. We empirically demonstrate the effectiveness of QuickSign by using four established NN-based detectors and evaluated all on attacks from four well-known benchmark datasets. We demonstrate that QuickSign produces signature rules that approximate, and at times improve, the performance of the NN models. Put simply, QuickSign provides the foundation to make research on NN-driven NIDS \textit{practical}. We release all of our artifacts.
\end{abstract}

\section{Introduction}\label{sec:intro}

\noindent
Machine learning has been extensively studied by research~\cite{apruzzese2023sokpragmaticassessmentmachine, zhang2024aoc, guo2026knowml,zhang2026hermes,xu2026entente} on Network Intrusion Detection Systems (NIDS). Particularly, Neural Networks (NN) have emerged as a promising alternative to traditional ``shallow'' learning algorithms (e.g., K-Nearest Neighbors~\cite{knn_ids, knn_ids2}), demonstrating advantages in detecting previously unseen attack variants~\cite{mirsky2018kitsune,lucid,trident,nguyen2019diot}, showing their effectiveness under limited data availability~\cite{tfusion,singla2019overcoming} and their ability to adapt to concept drift~\cite{insomnia,wahab2022intrusion}. There is even evidence that NN-based approaches are integrated into operational systems~\cite{roleOfML}.

Unfortunately, the output of NN-based models (at least those proposed in research) is not directly actionable for NIDS~\cite{sommer2010outside, wei2023xnids, han2021deepaid, neupane2022explainable}. The NN-based approaches typically envisioned in research papers (e.g.,~\cite{verkerken2026problem,wei2023xnids,insomnia,trident}) are ultimately classifiers---whose output is a binary decision (e.g., ``this input is malicious/benign''). For instance, unsupervised approaches (such as Kitsune~\cite{mirsky2018kitsune}) produce a score that is turned into an ``anomaly'' if such a score exceeds a given threshold; whereas supervised approaches (such as Trident~\cite{trident}) yield a pre-defined label (malicious/benign). Neither of these outputs is compatible~\cite{sun2022bridging} with the expectations of real-world NIDS---which operate on the concept of \textit{signature rules}~\cite{teuwen2025ruling} (we provide an example template of a Suricata~\cite{sree2024suricata} signature rule in~\autoref{fig:rule_def}).

In simple terms, signature rules represent the ``language'' used by human operators to triage security-noteworthy events occurring in a given network environment~\cite{di2026beyond}. For instance, the AsiaCCS'25 work by Teuwen et al.~\cite{teuwen2025ruling} opens with ``\textit{Many Security Operations Centers (SOCs) today still heavily rely on signature-based Network Intrusion Detection Systems (NIDS) such as Suricata.}'' Yet, as it can be seen by ~\autoref{fig:rule_def}, such a language does not directly allow integration of a binary decision produced by an NN-based detection approach. Compounding this incompatibility, NNs are intrinsically opaque~\cite{zhang2021survey}, and their decisions are not directly usable for triaging purposes by network operators~\cite{aversano2026suriot}, who cannot make sound decisions without understanding what led to flagging a given input as ``malicious''~\cite{neupane2022explainable}. Indeed, it is well known that there are simply not enough resources to investigate every alarm raised in a network~\cite{usenix_fp_study_soc,apruzzese2026sok,mink2023everybody}.

\begin{figure}[t]
\centering
\begin{lstlisting}[style=sigCompact]
alert <proto> <SrcIP> <SrcPort>   // Header
   -> <DstIP> <DstPort>
(
  msg:       <rule description>;
  flow:      <flow_state,direction>; // Flow state
  // Pattern description (body)
  tcp.flags: <FSRPAUCE>; dsize: min<>max; // Optional
  content:   <payload_content>;
  // Flow counting logic
  track <by_flow/by_src/by_dst>,
        count <match_count>,
        seconds <match_duration>;
  sid:       <unique_id>;
)
\end{lstlisting}
\caption{\textbf{Signature Rule Template} (Suricata format).}
\label{fig:rule_def}
\end{figure}

In this work, we build on the observation that there is a gap between learning-based detectors (including NN-based ones) and operational NIDS~\cite{sun2022bridging}. We seek to fix this gap by ``translating'' an NN model designed for NIDS to a format that complies with the expectations of human analysts, i.e., signature rules~\cite{khraisat2019survey,agrawal2022performance,mink2023everybody}. Such signature rules, besides \textit{enabling human triaging by design}, also come with the \textit{added benefit of being deployable in NIDS} (alongside existing rulesets), to automatically flag future occurrences of similar security-noteworthy events. This way, we aim to \textit{operationalize} NN developed for NIDS (NNIDS).

To this end, we propose \projectTitle, an end-to-end framework that automatically converts traffic flagged by an NNIDS into signature rules. The main intuition of \projectTitle is to train a NN model that is first trained to produce rule predicates that are compliant with any given signature engine (thereby enabling deployability); then, such a model is subject to cross-modal knowledge distillation to align its patterns to those of the NNIDS that is meant to be operationalized. To use \projectTitle, one needs to {\small \textit{(i)}}~let any NNIDS process some network-related data -- such as a raw packet capture (pcap), or some NetFlow records~\cite{vormayr2020my} related to a packet captures -- and, if such a NNIDS raises some alerts, {\small \textit{(ii)}}~submit the pcap trace to the NN developed via \projectTitle: {\small \textit{(iii)}}~such an NN will then generate signature rules for the malicious activities in the traffic flagged by the NNIDS, which are ready for manual inspection or deployment into any given signature engine.

\textbf{\textsc{Contributions}.} We seek to lay a foundation to operationalize NN-based detectors for NIDS (NNIDS). Specifically, to advance the state of the art in network security:

\begin{itemize}[leftmargin=*]
    \item \textit{We propose \projectTitle} (\autoref{sec:methodology}), an end-to-end framework to ``translate'' a NNIDS (whose outputs are intrinsically opaque to humans) into signature rules (which, by design, enable triaging by security operators) that can be readily deployed in signature engines such as Suricata.

    \item Through an empirical evaluation encompassing four established NNIDS (Kitsune~\cite{mirsky2018kitsune}, KnowML~\cite{guo2026knowml}, Trident~\cite{trident}, Lucid~\cite{lucid}) across four well-known benchmark datasets (\autoref{subsec:rule_eff}), we show that the rules generated via \projectTitle have a comparable effectiveness (detection-wise) to the considered NNIDS---thereby \textit{confirming the quality of the ``translation'' achieved by our framework}. Notably, however, \projectTitle{} raises significantly less alerts (e.g., Lucid raises 1.38M alerts whereas applying \projectTitle{}, after deduplication, yields only 487), \textit{facilitating triaging}.

    \item To further assess the intrinsic practical benefits of \projectTitle{}, we experimentally show (\autoref{subsec:rule_eff}) that \projectTitle{} yields rules that: {\small \textit{(i)}}~are substantially more effective than existing, and not NN-centered, approaches for automatic rule generation (Syrius~\cite{alcantara2021syrius} and Firma~\cite{rafique2013firma}), \textit{highlighting the importance of focusing on NNIDS};    
    while also {\small \textit{(ii)}}~matching the state-of-the-art rulesets in the field~\cite{EmergingThreatsOpenRules}, which are derived manually---whereas \projectTitle{} does not require a human in the loop. 
\end{itemize}
To shed further insights, we also carry out ablation studies on \projectTitle{} (\autoref{subsec:ablation}), and discuss a practical case study (\autoref{sec:case_study}). To foster reusability of our foundation, we release our prototype in our repository~\cite{repository}, which also includes additional results (e.g., on runtime) and technical details.

\vspace{0.3em}

\section{Background and Related Work}\label{sec:background}
\noindent
We outline basic concepts on NN for NIDS (\autoref{subsec:nnids}) and signature rules~(\autoref{subsec:signature_ids}), and then carry out a systematic literature review to highlight the research gap and related work (\autoref{subsec:related_work}).
\xinfan{commenting out the opening paragaraph for sace considerations}

\begin{figure}[t!]
\centering
\includegraphics[width=\linewidth]{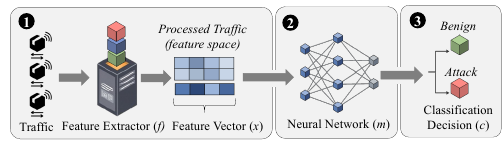}
\caption{\textbf{Example NNIDS architecture.}}

\label{fig:nn_architecture}
\end{figure}

\subsection{Neural Networks for NIDS}\label{subsec:nnids}
\noindent
In our work, we define the term Neural-Network-based NIDS (NNIDS) as ``detectors that employ a learned NN model to analyze network traffic and identify malicious activity occurring therein''; this notion is based on established work~\cite{apruzzese2026sok,taxonomy_of_ids,roleOfML}. NNIDS in the context of our work are thus
distinct from systems that monitor host activity such as processes and system
calls (Host-based IDS)~\cite{velox_usenix25,orthus, Kairos,sharif2024drsec}, and from systems
that employ NNs for other network applications such as traffic
classification decision without a clear security focus~\cite{mobile_llama,zhao2023yet}. Also, note that our notion does not imply that the NN model is the only component in the NIDS tasked with detecting malicious network activities (e.g., an NNIDS can also use ancillary modules based on rules, or on other detection mechanisms~\cite{taxonomy_of_ids, apruzzese2026sok}). 

\xinfan{the following  section could be skipped (repetition as pointed out by Giovanni),let me know if you agree: Even though there exist many learning-based approaches that can be integrated into NIDS~\cite{apruzzese2023sokpragmaticassessmentmachine}, various works have shown that neural networks can be particularly
effective for detection purposes, sometimes outperforming traditional ``shallow'' learning
algorithms---for instance, in online settings with limited labelled
data~\cite{zhang2024aoc, tfusion}, or when detecting complex and unseen attack
variants~\cite{mirsky2018kitsune,trident,lucid, vinayakumar2019deep,insomnia,wu2026guardians}. These findings motivate us to focus on ``deep learning'' models based on neural networks. }

A typical NNIDS comprises two components~\cite{guo2026knowml}, illustrated in \autoref{fig:nn_architecture}. \textbf{(1)}~The first is a \emph{Feature Extractor} ($f$), which ingests raw network traffic and converts it into a set of measurable features. Each feature encodes a characteristic of the traffic, e.g., payload size over a sequence of packets, such as the sizes of the last 100 packets. Note that the same feature may take different values depending on how packets are grouped~\cite{vormayr2020my}. The characteristics and grouping logic is known as \textit{flow definition}. A model's flow definition determines its ``measurement granularity''. Lucid~\cite{lucid}, for instance, defines a flow over a fixed time window, so we say it measures at window-level granularity.
\textbf{(2)}~The second is a \emph{Deployed neural-network} model ($m$), i.e., a NN that is trained on the extracted features and, at inference time, outputs a classification decision ($c$)---which can be a ``yes/no'' indicator subject to a threshold if the NNIDS is unsupervised, or a \textit{label} if it is supervised. As such, this classification decision is intended to be further processed before being triaged by human analysts~\cite{apruzzese2026sok, van2022deepcase, alertAggregation}.

\subsection{Signature Rules for NIDS}\label{subsec:signature_ids} 
\noindent
Signature-based (also known as knowledge- or misuse-based~\cite{khraisat2019survey}) detection approaches seek to identify attacks by matching traffic against \textit{signature rules} (henceforth, ``rules'' for short). These rules are human-written descriptions of known threats, which require analysts to dissect any given threat and code (in a rule) the characteristics that can lead to detecting such an attack if it occurs in the future. Rules are intrinsically practical: when a rule is triggered, not only the analyst is warned that a security-noteworthy event has occurred, but the analyst can, by inspecting the rule, quickly determine the reason that led the alarm to be triggered~\cite{liao2013intrusion}.

A signature-based detection system relies on a \textit{signature engine}, such as Snort~\cite{kumar2012signature}, Suricata~\cite{sree2024suricata}, or Zeek (formerly Bro)~\cite{bro_sd}, which takes network traffic (e.g., pcap) and a set of rules as input and produces \textit{alerts} as output. The rule in this context is a conjunction of \textit{predicates} such as {\small \texttt{flow:established; http.method; content:``GET''}}, where ``;'' denotes conjunction. 
\autoref{fig:rule_def} shows the format. The rule \textit{header} dictates the grouping logic, i.e., the ``measurement granularity'' (\autoref{subsec:nnids}) over which the pattern is detected (e.g., source and destination IPs), while the rule \textit{body} specifies the exact pattern to match against. Every rule carries a unique SignatureID (SID). When incoming traffic matches a rule, the engine raises an \textit{alert}. A recurring attack pattern may repeatedly trigger the same rule, and produce several alerts that share that SID. We refer to each of these alerts as a \textit{raw} alert. We reserve the term \textit{unique} alerts for those grouped by SID: this way, we can distinguish across different attack behaviors.

Throughout this paper, ``rules'' refers to signatures that match predefined patterns in network traffic, and are evaluated by signature engines such as Suricata. This is distinct from, and largely orthogonal to, approaches that take static files as input and produce file-matching rules in formats such as \texttt{YARA}~\cite{autoyara, ninan2026autopyara, li2023packgenome, zhdanov2019generation}, a rule language and matching engine that evaluates byte patterns over individual files or memory images, with no notion of network, e.g., flows and protocols.

\subsection{Research Gap (Systematic Literature Review)}\label{subsec:related_work}
\noindent
To establish the novelty of our work, we systematically reviewed research
published between 2010--2026 at established security conferences (USENIX Security,
NDSS, IEEE S\&P, ACM CCS, IEEE EuroS\&P, ACM AsiaCCS, ACSAC, RAID, SatML), machine
learning venues (NeurIPS, ICML, ICLR, AAAI, IJCAI), and the AISec and DLS/DLSP
workshops. We searched Semantic Scholar, Google Scholar, and dblp for papers
whose title or abstract contains a NIDS-related term ({\small ``network intrusion
detection'', ``intrusion detection'', ``anomaly detection'', ``attack
detection'', ``malicious traffic'', ``rule generation'', ``rule translation'',
``signature generation''}) \emph{and} a learning-related term ({\small ``neural network'',
``machine learning'', ``deep learning'', ``explanation''}), and expanded the search along the citation graph of the field's anchor papers. This yields 393 candidates. We read their abstracts to retain only those genuinely concerned with interpreting NN-centered methods for \emph{network-based} intrusion detection or with rule generation as scoped in \autoref{subsec:nnids}, discarding host- and provenance-based detectors (e.g.,~\cite{velox_usenix25,orthus}), malware and traffic-analysis classifiers (e.g.,~\cite{li2025foredroid, nPrint}), approaches for analyzing security events (e.g.,~\cite{lee2022sierra, van2022deepcase, he2023finer, han2021deepaid}), explanations without a security focus (e.g.,~\cite{jin2025logicad,huang2025ex, cai2025towards})\footnote{These are works that provide explanations tailored to specific applications; for example, \cite{huang2025ex} generates textual explanations of detected anomalies in videos using vision-language models.}, and work on adversarial robustness or dataset construction that does not engage the detector's output (e.g.,~\cite{flood2024bad, verkerken2026problem}). We thus obtain 15 papers (the full list of papers is available in our repository~\cite{repository}).

We then read these papers in full, asking whether any proposes a way to convert an NNIDS decision into a format that an analyst or a signature engine can act upon (\autoref{subsec:signature_ids}). Almost all fall into three categories. \textbf{(1)}~The first is explanation for security applications, where Trustee~\cite{jacobs2022ai} fits an interpretable surrogate model (a decision tree) to an opaque deployed model, while other work studies attribution methods for security~\cite{ndss_ics_fa_2024} or attributes the decisions of unsupervised NIDS~\cite{ex_alerts_anomaly}. These stop at an explanation and never yield a signature rule. 
\textbf{(2)}~The second is rule generation outside our setting. Firma~\cite{rafique2013firma} generates rules from malware traffic rather than from a model's decisions, WebSpotter~\cite{li2026achieving} generates WAF rules for HTTP-request filtering (which are not compatible with signature engines such as Suricata), and others target different domains such as Industrial Control Systems~\cite{feng2019systematic}, which don't generate signature rules as an output (as defined in~\autoref{subsec:signature_ids}).  
\textbf{(3)}~The third category, closest to ours, is rule generation from NNIDS decisions, where xNIDS~\cite{wei2023xnids} tailors feature attribution to NIDS by modeling temporal dependencies\footnote{We confirmed this by inspecting the code and contacting the authors.}, and Genos~\cite{genos}, IUA~\cite{IUA}, DBB~\cite{zhang2024dissect}, and GEAD~\cite{GEAD} derive rules from a deployed NNIDS. 
Although these approaches make model decisions more interpretable or support rule-based deployment, they do not produce rules deployable in signature engines (such as Suricata)
from arbitrary NNIDS feature spaces, and hence require manual intervention.\footnote{We confirmed this by checking whether the rules are generated from the NNIDS's own feature space, i.e., the source of the limitation~(\autoref{subsec:challenges}).} Through~\projectTitle{}, we seek to remove the necessity of a human in the loop, facilitating deployment.

\vspace{1mm}
\textbox{\textbf{Remark.} All such prior work proposed strong contributions to research in NIDS-related fields. Our literature review simply highlighted that we could not find a work that \textit{specifically} tackled the problem of converting NNIDS to rules that can be deployed in NIDS signature engines.}

\section{Scenario and Preliminaries}
\label{sec:scenario}

\noindent
Before describing our proposed framework, let us explain \textit{why it is needed}~(\autoref{subsec:motivation}) and \textit{why it is challenging} (\autoref{subsec:challenges}). Finally, we outline our envisioned threat model (\autoref{subsec:threat_model}).

\subsection{Motivation}\label{subsec:motivation}
\noindent
We justify why \projectTitle{} is helpful for NIDS contexts.

\textbf{Limitations of NNIDS outputs.} The outputs of NNIDS are classification decisions, which do not say anything more than ``there is a security-noteworthy event''. Manual inspection of the decisions is impractical for two reasons. First, an NNIDS may measure at fine granularity, for example per packet~\cite{mirsky2018kitsune}. An attack built on recurring behavior~\cite{hwang2022you, alertFlooding}, such as a SYN flood, can therefore raise an unmanageable number of anomalies~\cite{apruzzese2026sok}. Second, given the high base rate of benign network traffic~\cite{baseRateFallacy}, the anomalies might be accompanied by a substantial number of False Positives (FPs), a well-known issue in the literature that overloads human analysts~\cite{alertFatigueSurvey, vermeer2023alert, usenix_fp_study_soc}. Thus, the output of NNIDS, on its own, is not particularly useful to human analysts~\cite{mink2023everybody}---not even by using so-called explanation/attribution-based methods, as we will thoroughly discuss in \autoref{subsec:challenges}.

\textbf{Signature vs Learning-based NIDS.} A plausible observation on our goal would be: ``why converting NNIDS into rules---can't one just use signature-based detectors? What is the added value of NNIDS?'' The answer is twofold. First, because of feasibility: signature-based approaches rely on rulesets whose creation has humans in the loop~\cite{di2026beyond,teuwen2025ruling}. Second, because of coverage: human-written rules rely on analyses of prior threats, and may not be enough to ``catch'' novel forms of attacks---and this is what learning-based approaches promise~\cite{sommer2010outside,khraisat2019survey, agrawal2022performance}. 
Essentially, converting NNIDS into rules enables one to get the benefits of learning-based approaches (automation and chances of detecting ``unknown'' threats) while also getting the practical benefits of rules (e.g., understandability). Such a goal is also supported by a recent survey of human analysts, revealing that rules should be used alongside NNIDS to be operational~\cite{mink2023everybody}.

\begin{figure}[t!]
\centering
\scalebox{0.9}{\includegraphics[width=1.1\linewidth]{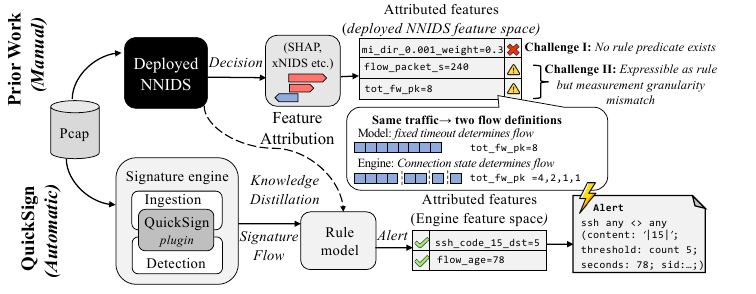}}%
\caption{\textbf{\projectTitle vs prior work.} Prior work (top) stops at feature attribution, leaving features that have no rule predicate (\textit{Challenge I}) or that the signature engine measures at a different granularity (\textit{Challenge II}); converting flagged traffic into a rule therefore still requires manual inspection. \projectTitle (bottom) instead trains a student model on the signature engine's own features and aligns it with the deployed NNIDS via knowledge distillation, so its output is convertible to rules without human intervention.}
\label{fig:motivation}
\end{figure}

\subsection{Development Challenges (and Comparison)}
\label{subsec:challenges}
\noindent
A direct conversion from NNIDS decision into signature rule is impractical---not even by relying on attribution/explanation methods. In what follows, we explain why.

\textbf{Context.} To illustrate this impracticality, we provide in \autoref{fig:motivation} an overview of how prior work on NNIDS applied well-known explainability techniques to post-process the output of NNIDS (top row), and compare it with the vision of \projectTitle{} (bottom). Importantly, \projectTitle{} does not seek to ``augment'' the output of a NNIDS---rather, it uses a NNIDS as a basis to generate rules. At a very high level, this is achieved by developing a \textit{rule model} by training a NN on signature flows (discussed in~\autoref{subsec:signature_flow}); such rule model is then used to derive a \textit{student model} by applying knowledge distillation on the NNIDS (which we refer to as ``teacher model'' to align with established terminology).

\textbf{Differences.} With reference to \autoref{fig:motivation}, consider an unsupervised NNIDS that raises an anomaly. To identify which features caused it (the output of \fullcirclednum{1},~\autoref{fig:nn_architecture}), one applies a feature attribution technique such as SHAP~\cite{lundberg2017unified,mia2024visually} or IG~\cite{IntegratedGradients}, which are common approaches for explaining a model's decision. The top part of~\autoref{fig:motivation} visualizes this process. Starting from this output, we walk through the steps required to convert the decision into a rule---which underpin the two challenges that must be overcome to faithfully carry out this process.
\begin{itemize}[leftmargin=*]
    \item \textit{Challenge I: No Corresponding Predicate.} A rule is a conjunction of predicates (\autoref{subsec:signature_ids}), and many NNIDS features have no predicate counterpart. In \autoref{fig:motivation} (top), {\small \texttt{mi\_dir\_0.001\_weight}} (from Kitsune~\cite{mirsky2018kitsune}) is a decayed statistic that cannot be expressed via predicates. Therefore, such an ``explanation'' cannot be translated to a rule. 
    \item \textit{Challenge II: Mismatched Measurement Granularity.} Take the feature {\small \texttt{tot\_fw\_pk}} (from~\cite{cic_17_18_ids_dataset}),
    which, when equal to 8, may denote a malicious input. Such a relationship could be translated into a rule such as {\small \texttt{count=tot\_fw\_pk}}. The problem is the granularity: the NNIDS computes it over traffic grouped by its own logic---whereas the signature engine computes it over flows defined by its configuration file. The same trace therefore yields different values on each side. In \autoref{fig:motivation} (middle), the NN's single flow (of 8 packets) becomes four engine flows (of 4, 2, 1, 1 packets). Converting the feature then requires tracing the decision back to the exact packets behind the value and re-segmenting them by hand---which is beyond the scope of feature attribution methods.
\end{itemize}
Put simply, in developing \projectTitle{}, we need to overcome the above mentioned challenges, which is not trivial. Such difficulties may explain why, to our knowledge (\autoref{subsec:related_work}), we are the first to tackle this problem, and our contributions hence are meant as a foundation for future work.

\subsection{Threat Model and Deployment Environment}\label{subsec:threat_model}
\noindent
We consider the typical scenario (e.g.,~\cite{apruzzese2023sokpragmaticassessmentmachine}) where an adversary has compromised one or more hosts within a network perimeter and uses them to carry out illegitimate operations (e.g., botnet/C\&C communications~\cite{bilge2012disclosure, tegeler2012botfinder}, data exfiltration~\cite{sabir2021machine}, brute forcing~\cite{verkerken2026problem}, or port scanning~\cite{cic_17_18_ids_dataset}). 

The targeted organization has a NNIDS that is trained to detect such attacks by analyzing the network traffic produced as a result of the adversary's operations~\cite{sperotto2010overview, hypervision, whisper}. Following recent guidelines~\cite{apruzzese2026sok}, the attacker \textit{cannot} access any element within the NIDS infrastructure: against a similar attacker the NNIDS cannot be expected to work well~\cite{apruzzese2026sok}.
Such a NNIDS consists of a feature extractor $f$ that can extract any feature from the underlying network traffic; and a NN model $m$ that can have any architecture (\autoref{fig:nn_architecture}).

\projectTitle{} is designed to be deployed in this generic setting. \projectTitle{} treats the pair $(m, f)$ as fixed and requires no recalibration, retraining, or modification. To apply \projectTitle{}, it is necessary to have access to the parameters of the trained model $m$ and to its training data (required to apply knowledge distillation): this requirement is trivial to meet if the organization controls the deployed~NNIDS. 

During inference, \projectTitle takes as input a packet capture (pcap) that the NNIDS has analyzed (potentially after some transformation to a given feature space) and in which at least one attack was detected (either as an ``anomaly'' for unsupervised NNIDS, or as an attack label for supervised NNIDS). 
This setting has three possible, and not mutually exclusive, outcomes:
\begin{itemize}[leftmargin=*]
    \item \projectTitle generates rules that detect the attacks flagged by the deployed model.
    \item Since \projectTitle receives the entire pcap trace, the generated rules may capture attacks contained in the pcap trace but which the deployed NNIDS failed to~detect.
    \item The generated rules may stay silent on traffic flagged by the NNIDS. This outcome is desirable if such traffic is benign, as it prevents false positives (but not otherwise).
\end{itemize}
If the deployed model flags no traffic as malicious within any given pcap trace, \projectTitle receives no input, and hence generates no rules. Clearly, \projectTitle is not expected to yield rules that work against attacks that cannot be detected by the NNIDS.\footnote{Like any detection mechanism, the rules that \projectTitle generates may expose an attack surface. An adversary aware of a rule's predicates could craft traffic that evades it, or could inject crafted traffic to mislead the rule generation process itself~\cite{perdisci2006misleading, newsome2006paragraph, chung2006allergy}. However, such an attacker would violate our threat model as such knowledge would require access to the NNIDS infrastructure. Hence, adapting rules to remain robust against such adversaries is out of the scope of this paper, and we leave it to future work.}

\begin{figure*}[t]
    \centering
    \includegraphics[width=1\textwidth]{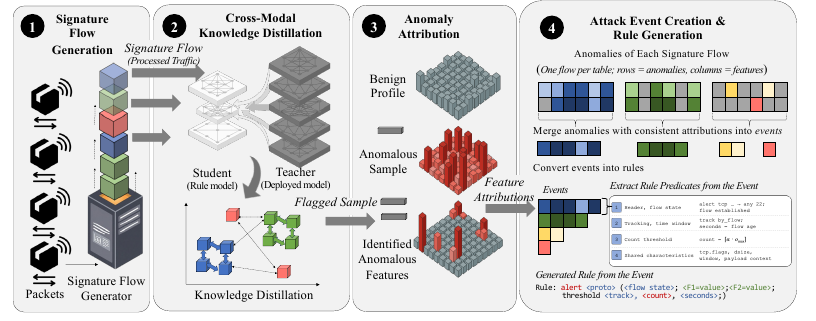} 
\caption{\textbf{Overview of the \projectTitle framework.} \projectTitle takes raw network traffic and parses it through the signature engine to extract signature flows (Step 1). The extracted flows are forwarded to a student model distilled with a frozen teacher model (the deployed NNIDS) via cross-modal knowledge distillation (Step 2). When the student flags a packet as anomalous (flagged sample), we perform anomaly attribution to identify which features caused the anomaly (Step 3). Finally, we merge consecutive anomalies of a signature flow whose attributed features are consistent into attack events and convert each event into a deployable rule (Step 4). Each square is a feature, and a gray square \protect\csq{gray} is not attributed, a colored square \protect\csq{YellowGreen} is attributed to the anomaly, and darker colors (e.g., \protect\csq{OliveGreen}) indicate greater contribution.}
    \label{fig:pipeline}
\end{figure*}

\section{\projectTitle Framework}\label{sec:methodology}
\noindent
We now present our proposed framework, \projectTitle{}, starting by providing an overview (\autoref{subsec:overview}), shown in \autoref{fig:pipeline}. Then, for a comprehensive and formal description, we introduce the technical notation (\autoref{subsec:notation}). Finally, we detail each of the four components of \projectTitle{} (\autoref{subsec:signature_flow} to \autoref{subsec:attack_story}).

\subsection{Overview}
\label{subsec:overview}
\noindent
As we anticipated (in \autoref{subsec:threat_model}),
\projectTitle takes as input a packet capture (pcap) flagged by the deployed NNIDS and outputs signature rules that detect the attack pattern captured in that trace. The framework comprises two building blocks. The first, rule model training, runs offline and produces a rule model (neural network) that detects in a feature space compatible with signature rules, and is aligned with the deployed NNIDS (\fullcirclednum{1}-\fullcirclednum{2}, addressing \textit{Challenges I-II}, \autoref{subsec:challenges}). The second, rule generation, runs at inference time and converts the student model’s decisions on flagged traffic into signature rules (\fullcirclednum{3}-\fullcirclednum{4}). \autoref{fig:pipeline} illustrates the overall architecture, with each component described below: 

\vspace{0.3em}
\noindent \fullcirclednum{1} \textbf{Signature Flow Generation (\autoref{subsec:signature_flow}).} This component extracts features according to the signature engine's flow definition, so that 
the rule model's measurement granularity matches the signature engine’s, ensuring that every decision of the rule model is taken over quantities that the engine measures, and can hence be expressed with rule predicates.

\vspace{0.3em}
\noindent \fullcirclednum{2} \textbf{Cross-Modal Knowledge Distillation (\autoref{subsec:model_alignment}).} This component applies knowledge distillation on the (trained) rule model so that it aligns with the deployed NNIDS. As a result, the ``distilled'' rule model (which is an anomaly detector in its own right) is guided by what the deployed NNIDS has learned from the same traffic, which leads to more specific rules w.r.t. the ``vanilla'' rule model (tested~in~\autoref{subsec:ablation}).  

\vspace{0.3em}
\noindent \fullcirclednum{3} \textbf{Anomaly Attribution (\autoref{subsec:anomaly_attribution}).} At inference time, this component identifies the features that contributed to the decisions of the student model (i.e., the ``distilled'' rule model). Only these features are converted into rule predicates.

\vspace{0.3em}
\noindent \fullcirclednum{4} \textbf{Attack Event Creation and Rule Generation (\autoref{subsec:attack_story}).} This component groups anomalies with similar behavior into attack events and converts each event into a signature rule built from the predicates selected in \fullcirclednum{3}. Grouping prevents redundant rules that describe the same behavior.

\subsection{Formal Notation}\label{subsec:notation}
\noindent
Subscripts $S$ and $T$ denote the rule (student) and teacher models; $i$ indexes packets and $j \in \{1,\dots,d_S\}$ features, e.g., $x_{S,i,j}$. The feature extractors map a raw packet $x_i \in \mathcal{X}$ to $x_{S,i} = f_S(x_i) \in \mathbb{R}^{d_S}$ and $x_{T,i} = f_T(x_i) \in \mathcal{X}_T$, the teacher's input space. With $h^{(l)}$ a model's sub-network up to layer $l$, $S_i = h_S^{(l_S)}(x_{S,i}) \in \mathbb{R}^{m_S}$ and $T_i = h_T^{(l_T)}(x_{T,i}) \in \mathbb{R}^{m_T}$ are the representations at the distillation layers $l_S$ and $l_T$; $(f_T, h_T)$ is the deployed pair $(f, m)$ of \autoref{subsec:nnids}. The rule/student model is a denoising autoencoder with encoder $E_\phi = h_S^{(l_S)} : \mathbb{R}^{d_S} \to \mathbb{R}^{m_S}$ and decoder $D_\theta : \mathbb{R}^{m_S} \to \mathbb{R}^{d_S}$ (parameters $\phi$, $\theta$). Its reconstruction is $\hat{x}_{S,i} = D_\theta(E_\phi(\tilde{x}_{S,i}))$ during training, where $\tilde{x}_{S,i} = x_{S,i} + \epsilon$ with $\epsilon \sim \mathcal{N}(0, \sigma^2 I_{d_S})$ and noise level $\sigma$, and $\hat{x}_{S,i} = D_\theta(E_\phi(x_{S,i}))$ at inference. The linear map $Z_{S,i} = g_S(S_i) = W S_i + b$, with $W \in \mathbb{R}^{m_T \times m_S}$ and $b \in \mathbb{R}^{m_T}$, projects $S_i$ into the teacher's representation space; $I(\cdot)$ is the identity map. $\|\cdot\|_2$ is the Euclidean norm; $\mathcal{L}_{\mathrm{T}}$ and $\mathcal{L}_{KD}$ are the task (reconstruction) and distillation losses.

For detection, $e_{i,j} = (x_{S,i,j} - \hat{x}_{S,i,j})^2$ is the reconstruction error of feature $j$ of packet $x_i$ and $a_i = \sum_{j=1}^{d_S} e_{i,j}$ its anomaly score. K-means on the $S_i$ yields $K$ clusters; $k(i)$ is the cluster of $x_i$ and $\tau_k$ the threshold of cluster $k$. $P_a \in (0,1]$ is the fraction of a packet's error over its non-zero features that the attributed feature set $\mathcal{A}_i \subseteq \{1,\dots,d_S\}$ must cover. For the $t$-th anomaly of a signature flow, $\mathcal{A}_t$ and $e_{t,j}$ are its attributed set and errors, and $j^*_t = \arg\max_{j \in \mathcal{A}_t} e_{t,j}$ is its dominant feature; $\gamma \in (0,1]$ is the minimum fraction of that feature's error that must persist between consecutive anomalies of one event. Finally, $\alpha > 0$ scales $o_{\max}$, the maximum number of occurrences of an event's pattern in its flow, into the rule's count threshold $\lceil \alpha\,\cdot  o_{\max} \rceil$, so a higher $\alpha$ makes the rule stricter (we will assess this in~\autoref{app:hyperparameter_study}).

\begin{figure}[t!]
  \centering
  \scalebox{0.9}{\includegraphics[width=1.1\linewidth]{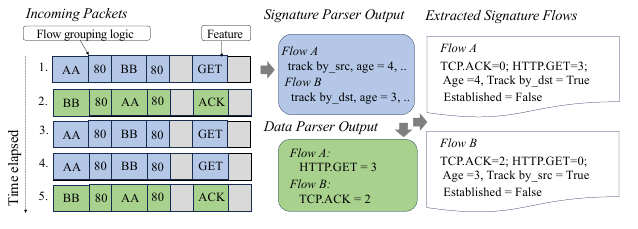}}%
    \caption{\textbf{Signature Flow Generation Process}. Raw packets (left) are segmented into flows according to the engine's grouping logic. The data parser then extracts features for each flow (right).}
    \label{fig:sig_flow}
\end{figure}

\subsection{\texorpdfstring{Signature Flow Generation \fullcirclednum{1}}{Signature Flow Generation  (1)}}\label{subsec:signature_flow}
\noindent
To overcome the challenges in~\autoref{subsec:challenges}, a model whose decisions are to become rules must match the measurement granularity of the signature engine and operate on features that correspond to rule predicates. We therefore train the rule model on features extracted exactly as the engine computes them. To generate the features we create \textit{signature flow generator} which plays the role of $f$ in \autoref{fig:nn_architecture} for the rule model and is written $f_S(\cdot)$ in \autoref{fig:kd_process}. We refer to the engine's flow definition as the \emph{signature flow}.

Signature flows provide three advantages for rule generation. First, they determine the grouping logic of each predicate  (\autoref{subsec:signature_ids}), which counts packets by destination (\texttt{by\_dst}), by source (\texttt{by\_src}), or by flow (\texttt{by\_flow}). Second, they capture the flow state exactly as the engine tracks it, including whether the flow is established, its age, and its direction (\texttt{to\_server} or \texttt{to\_client}). Third, because decisions are attributed to signature flow features, \projectTitle can group decisions that reflect the same behavior and thus avoid generating redundant rules (\autoref{subsec:attack_story}).

The generator consists of two components with distinct responsibilities. The \textit{signature parser} determines the measurement granularity. Given a pcap trace (left, \autoref{fig:sig_flow}), it groups packets into flows according to the engine's grouping logic as illustrated in the top middle box of \autoref{fig:sig_flow}. Because this logic mirrors the internals of a specific signature engine, the signature parser is engine-specific (\autoref{sec:eval} describes our prototype for Suricata). The \textit{data parser} then extracts the feature values of each flow from the pcap trace using tshark~\cite{tshark} (middle, \autoref{fig:sig_flow}) (see detail in \autoref{app:signature_flow}). Unlike the signature parser, the data parser is engine-agnostic. This separation makes the generator easy to adapt; supporting a new signature engine requires replacing only the signature parser. Hereafter, $f_S(\cdot)$ denotes the extraction of signature flows from network traffic.

\subsection{\texorpdfstring{Cross-Modal Knowledge Distillation \fullcirclednum{2}}{Knowledge Distillation for Alignment  2}}\label{subsec:model_alignment}
\noindent
Signature flow generation ensures that the rule model matches the measurement granularity of the signature engine. On its own, however, the rule model works as a standalone anomaly detector that is independent of the deployed NNIDS (we empirically quantify what it achieves alone via ablation studies in~\autoref{subsec:ablation}). To transfer the knowledge from the deployed model, we apply post-hoc knowledge distillation (as similarly done in, e.g.,~\cite{yagiz2024transforming}). The process has two stages. First, we train the rule model on signature flows by minimizing the task loss (learning the profile of benign traffic as the signature engine measures it). Second, we distill knowledge from the deployed model into the trained rule model (illustrated in \autoref{fig:kd_process}); the full process is detailed below. Note that we frame the knowledge distillation as a cross-modal problem, since the student and teacher extract different features from the same underlying traffic.

\subsubsection{Task Loss}
We employ a denoising autoencoder (DAE)~\cite{daeVincentBengio} as the rule model and use it as an anomaly detector. DAEs have been shown to be effective in detecting attacks in noisy environments, e.g., under packet loss and retransmissions~\cite{dae_ids, dae_ids2, dae_ids3}. Moreover, a DAE is trained on benign traffic only, so the rule model needs no attack labels; this enables \projectTitle to work with both supervised and unsupervised models (\autoref{sec:eval}). The rule model aims to minimize the loss (see~\autoref{subsec:notation} for the notation)~\cite{daeVincentBengio}:

\begin{equation} \label{eq:task_loss} \mathcal{L}_{\mathrm{T}}(\phi,\theta) = \frac{1}{d_S} \lVert x_{S,i} - \hat{x}_{S,i} \rVert_2^2, \quad \hat{x}_{S,i} = D_\theta(E_\phi(\tilde{x}_{S,i})), \end{equation}

i.e., the Mean Squared reconstruction Error (MSE), averaged over mini-batches of benign training packets. The DAE is a lightweight symmetric four-layer MLP (encoder, bottleneck, decoder, output).

\subsubsection{Knowledge Distillation Loss}
Once the rule model is trained, we keep the teacher model frozen and distill it into the rule model post hoc, obtaining the student model. We make no assumption about the feature space, architecture, or learning paradigm of the deployed NNIDS. The only requirement is read access to one intermediate activation of the teacher model for every packet, which the operator running the model has.  

Because the two models may differ in task (e.g., a supervised classifier versus an unsupervised autoencoder) and in output, their outputs cannot be matched as in classical logit distillation~\cite{hintonKD}. Instead, we match intermediate representations, following hint-based distillation~\cite{Fitnet} and cross-modal supervision transfer~\cite{gupta2016cross}, as intermediate layers carry the representation a model has learned of its input~\cite{lenc2015understanding}, which is precisely the knowledge we want to transfer. We hypothesize that for network-based NNIDS trained on heterogeneous feature spaces extracted from the same underlying traffic, knowledge transfer is enabled via distillation by \textit{comparing} what the student and teacher models have learned from the \textit{same} packet $x_i$, which supports the student in learning the teacher's knowledge (empirically validated in~\autoref{subsec:ablation}). Note that distillation does not replace what the student has learned on signature flows, it adds the guidance of the teacher on top of it. We separate the two contributions in~\autoref{subsec:ablation}.

\begin{figure}[!t]
    \centering
    \includegraphics[width=0.86\columnwidth]{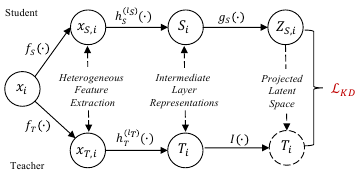} 

\caption{\textbf{\projectTitle's Knowledge Distillation Process.} The same packet is processed into different feature spaces by the student and teacher extractors ($f_S$, $f_T$), each model's intermediate representation is extracted ($S_i$, $T_i$), and the student's is projected into the teacher's latent space ($Z_{S,i}$), where $\mathcal{L}_{KD}$ compares them.}

    \label{fig:kd_process}
\end{figure}

\autoref{fig:kd_process} summarizes the process. A packet $x_i$ is mapped to the two feature spaces, $x_{S,i} = f_S(x_i)$ for the student model (top) and $x_{T,i} = f_T(x_i)$ for the teacher model (bottom); $x_T$ may be a vector or matrix depending on the feature extractor used. Let $h_S^{(l_S)}$ and $h_T^{(l_T)}$ denote the sub-networks of the two models up to the layers $l_S$ and $l_T$ selected for distillation. The intermediate representations of the $i$-th packet are $S_i = h_S^{(l_S)}(x_{S,i}) \in \mathbb{R}^{m_S}$ and $T_i = h_T^{(l_T)}(x_{T,i}) \in \mathbb{R}^{m_T}$, where $T_i$ is flattened to a vector if necessary. For the student model we distill into the bottleneck, so $h_S^{(l_S)} = E_\phi$ and $S_i$ is the bottleneck code of \autoref{eq:task_loss}. (The choice of $l_T$ for each teacher model is given in~\autoref{app:layer_choice}). Since $m_S \neq m_T$ in general, we project the student model's representation into the space of the teacher model with a linear map $g_S(S_i) = W S_i + b$~\cite{gupta2016cross, lenc2015understanding}, $W \in \mathbb{R}^{m_T \times m_S}$, $b \in \mathbb{R}^{m_T}$, obtaining $Z_{S,i} = g_S(S_i)$. The representation of the teacher model is used as is ($I(\cdot)$ in \autoref{fig:kd_process}): the teacher model is never modified and the student model keeps its architecture and bottleneck dimension. The distillation loss is the mean squared distance between the projected student model representation and the teacher model representation: 
\begin{equation} \label{eq:alignment} 
\mathcal{L}_{KD}(\phi, W, b) = \frac{1}{m_T} \lVert T_i - Z_{S,i} \rVert_2^2.  \end{equation} 
During distillation the task loss (\autoref{eq:task_loss}) is not minimized.

\subsection{\texorpdfstring{Anomaly Attribution \fullcirclednum{3}}{Anomaly Attribution (3)}}\label{subsec:anomaly_attribution}
\noindent
In \projectTitle, anomaly attribution identifies the features responsible for each student model decision. 
 These features serve as the grouping criterion for de-duplication, since decisions attributed to the same features represent the same behavior. \projectTitle groups such decisions into a single attack event and thus avoids generating redundant rules (\autoref{subsec:attack_story}). Since the student model is an anomaly detector, attribution involves two steps. First, we set a threshold that determines whether an input $x_i$ is anomalous enough to proceed to de-duplication and rule generation. Second, we identify the minimal set of features that contributed to the decision for $x_i$. We detail both steps below.

\vspace{0.3em}

\noindent\textbf{Threshold Selection.}
Network traffic is inherently heterogeneous and normal behavior varies across traffic types, e.g., high throughput may be expected for bulk SCP transfers but is anomalous for ICMP traffic. Hence, a single global threshold might fail to adapt to this heterogeneity. Following prior work~\cite{orthus}, we employ K-means clustering~\cite{kMeans} to address this problem. Clustering is performed on the bottleneck representations $S_i$ of the student model for the validation set. The number of clusters is selected by choosing the value of $K$ that maximizes the silhouette score on this set. For each cluster $k \in \{1, \dots, K\}$, we set a threshold $\tau_k$  on a validation set. A packet $x_i$ assigned to cluster $k(i)$ is classified as anomalous when its anomaly score $a_i$ across all features exceeds the assigned cluster threshold: 
\begin{equation}\label{eq:threshold}
   a_i = \sum_{j=1}^{d_S} e_{i,j} > \tau_{k(i)}, 
\end{equation}
where $e_{i,j}$ is the per-feature reconstruction error (\autoref{subsec:notation}).
 
\vspace{0.3em}

\noindent\textbf{Feature Attribution.} Once an anomaly is raised we use feature attribution to identify the features responsible for it. Rather than relying on generic attribution methods such as SHAP~\cite{lundberg2017unified}, which require tens to hundreds of forward or backward passes per sample to approximate attributions~\cite{covert2021improving}, we exploit the structure of the detector. Specifically, we use the anomaly score $a_i$, which is the sum of the per-feature reconstruction errors $e_{i,j}$ (anomaly signal of $e_{i,j}$). The contribution of feature $j$ is exactly $e_{i,j}$ and needs no approximation. Following prior work on reconstruction-based attribution~\cite{ndss_ics_fa_2024, downing2021deepreflect}, we recover the minimal set of features that explains the anomaly in two steps. First, we exclude features whose raw value is zero; those are tail error cases that contribute marginally to the error. Second, we sort the remaining features by error in descending order and keep the smallest set whose cumulative error reaches a fraction $P_a$ of the total (in our experiments, we set $P_a$ to 80\%, chosen by analyzing feature attributions over attack traces in the validation set, since above this value the retained set admits features with marginal contribution and below it the set drops features that correspond to attack behavior).

\subsection{\texorpdfstring{Attack Event Creation and Rule Generation \fullcirclednum{4}}{Attack Event and Rule Generation (4)}}\label{subsec:attack_story}

\begin{figure}[t!]
  \centering
  \scalebox{1}{\includegraphics[width=1\linewidth]{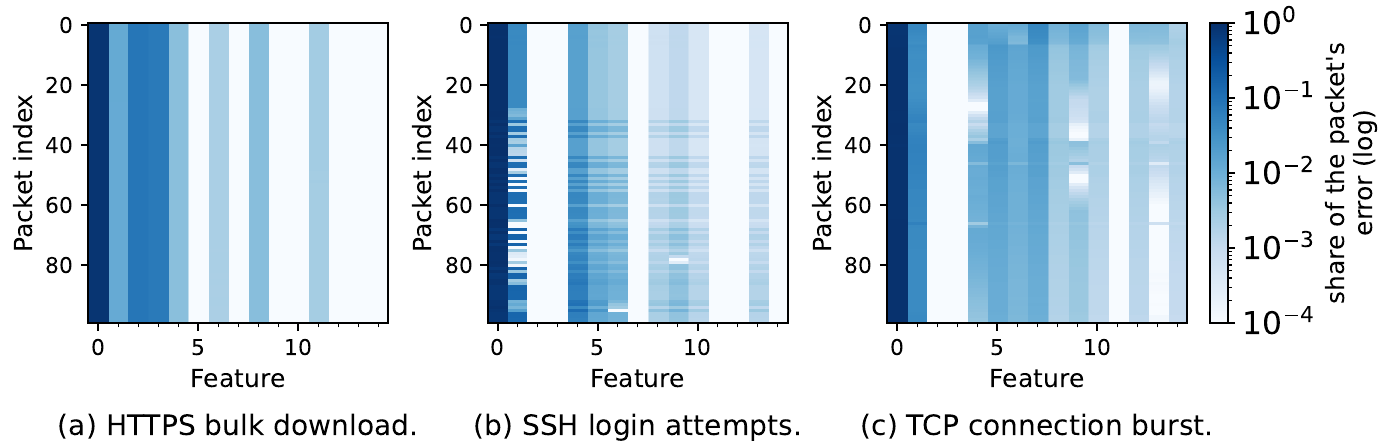}}%
    \caption{\textbf{Feature Attribution Over Time for a Single Event.} Each panel shows the first 100 anomalies that the student model raises for one event in capture order (rows), and the share of each anomaly's reconstruction error carried by each feature (columns, log scale).}
    \label{fig:attack_event}
\end{figure}

\noindent\textbf{Merging Anomalies into Attack Events.}
A single attack may comprise several events, each consisting of many similar anomalous packets. For example, an FTP Brute Force attack may involve a port scan, repeated login attempts, and data exfiltration. To avoid generating one rule per packet or per repetition of the same behavior, \projectTitle groups anomalous packets into events and generates one rule per event. We derive the merging criteria from three observations on attributions within a single event (\autoref{fig:attack_event}). \textit{(i)} The attribution may remain constant. For example, in the HTTPS bulk download (panel~a), the server continuously streams large encrypted records, so the attribution consistently falls on the payload size and direction features. \textit{(ii)} The attribution may fluctuate around a stable dominant feature. For example, in the SSH login attempts (panel~b), every attempt repeats the same authentication exchange, so the connection features dominate, while the payload size features fluctuate with password length. \textit{(iii)} Secondary features may fade while the dominant ones persist. For example, in the TCP connection burst (panel~c), the attacker opens connections at a high rate, so the TCP flag and connection state features dominate, while secondary features such as \texttt{tcp\_syn\_count\_src} fade after connection establishment. By \textit{(i)} and \textit{(iii)}, the attributed feature set of an event never grows. We therefore require $\mathcal{A}_{t+1} \subseteq \mathcal{A}_t$, so anomaly $t+1$ joins the event of anomaly $t$ only if it adds no new features. By \textit{(ii)}, the dominant error varies but persists. We therefore also require $e_{t+1,j^*_t} \geq \gamma\, e_{t,j^*_t}$, where $\gamma \in (0,1]$ lets the dominant error drop to a fraction of its previous value while still allowing it to grow as the attack intensifies (fluctuation tolerance).

\vspace{0.3em}

\noindent\textbf{Rule Generation.} The final stage converts each attack event into a signature rule. The input is an attack event, that is, a sequence of consecutive anomalies whose attributions satisfy the merging conditions above. To generate rules, we follow four steps, which we illustrate with the example in \autoref{fig:quicksign_rule} (see \autoref{sec:case_study} for more rules).

\begin{figure}[htbp]
\centering
\begin{lstlisting}[style=sigCompact]
alert tcp any any -> any 22 // Rule header
(
  msg: "QuickSign rule ..";
  flow: established,to_server; // Flow state
  // Event Characteristics
  tcp.flags: PA; dsize: 1<>63;
  window: 501; tos: 0;
  content: '|00 00 00 2c 06 1e 00 00 00 20|';
  offset: 0; depth: 10; ...;
  track by_flow, // Flow counting logic
    count 24, seconds 781;
  sid: 1;
)
\end{lstlisting}
\caption{\textbf{\projectTitle Rule in Suricata}.}
\label{fig:quicksign_rule}
\end{figure}

First, we derive the rule header and flow state from the event's signature flow (we take the event’s first anomaly, but any would work, since they all belong to the same signature flow). The header specifies the protocol and destination port (L1), and the flow state specifies whether the flow is established and its direction (L4). Second, we set the counting logic (\texttt{track}, L10) according to the attributed features, and the time window (\texttt{seconds}, L11) according to the age of the signature flow. Third, we set the count threshold (\texttt{count}, L11), which specifies how many matching packets the engine must observe before raising an alert. We compute it as $\texttt{count} = \lceil \alpha \cdot o_{\max} \rceil$, where $o_{\max}$ is the maximum number of occurrences observed within the event's flow and $\alpha > 0$ is a multiplier (see~\autoref{app:hyperparameter_study} for an analysis of how $\alpha$
affects the rule generation process). Finally, we extract the characteristics shared by the event’s packets. These include the attributed packet attributes, namely TCP flags, payload size (expressible as a range using \texttt{<>}), window size, and type of service (L6--L7), as well as invariant payload tokens and their positions (L8--L9). We extract the latter following prior work on signature generation~\cite{newsome2005polygraph, Hamsa, yegneswaran2005architecture}.

\section{Evaluation}\label{sec:eval} 

\noindent
First and foremost, to show that \projectTitle{} is effective, we need to 
compare its performance with the NNIDS it tries to operationalize, and alternative approaches for automated and manual rule generation
(\autoref{subsec:rule_eff}). Next, we separate, through an ablation study, what our rule model achieves on its own from what the deployed NNIDS contributes (\autoref{subsec:ablation}).

\subsection{Implementation and Experiment Setup}\label{subsec:setup} 
\noindent
We run all our experiments on a server with: Ubuntu 20.04 OS, 2.6GHz 32-core AMD EPYC-Milan CPU, 128GB RAM, and an NVIDIA A100 80GB GPU (runtime in \autoref{app:hyperparameter_study}).

\textbf{Baseline systems.} The first step to implement \projectTitle{} is finding suitable NNIDS that can be used for knowledge distillation. To this end, we identified four established NNIDS encompassing distinct architectural families and feature spaces: 
Kitsune~\cite{mirsky2018kitsune} (unsupervised ensemble of 
autoencoders over packet-level features); Trident~\cite{trident} (U-Net-based supervised binary classifier using flow-level features); 
Lucid~\cite{lucid} (CNN-based supervised classifier, which we adapted to multi-class classification; window-level features);
as well as KnowML~\cite{guo2026knowml} (Denoising Autoencoder, packet-level features). 
We use these NNIDS as teacher models to distill the student models used by \projectTitle{}, and compare \projectTitle{} against baseline detectors.
Moreover, we compare \projectTitle{} with two automated rule generators which also emit deployable signature rules: the well-known Firma~\cite{rafique2013firma} (from 2013) and the more recent Syrius~\cite{alcantara2021syrius}. 
Finally, we compare with  the v7.0.3 Emerging Threats Open ruleset (ET)~\cite{EmergingThreatsOpenRules}\footnote{Explanation-based methods (e.g., xNIDS~\cite{wei2023xnids}, Genos~\cite{genos}, IUA~\cite{IUA}) are out of scope since they
target different execution environments, and do not directly produce rules compatible with NIDS signature engines---preventing fair comparison (our manual intervention would introduce bias).},

the state-of-the-art in manually-engineered rules.

\textbf{Datasets and Splits.}
Our evaluation spans data collected from four widely-used benchmark datasets in the NIDS domain: CIC-IDS2017~\cite{cic_17_18_ids_dataset} as ``fixed'' in~\cite{trobleshooting}, CICIoT2023~\cite{neto2023ciciot2023}, Aposemat IoT-23~\cite{aposmat_cicIot23}, and DataSense-IIoT-25~\cite{firouzi2025datasense}. For a consistent assessment, we focus on five attack categories found in these datasets: Brute Force, Volumetric DoS/DDoS, Non-Throughput DoS (NT), Botnet and Malware C\&C. 
To avoid data snooping~\cite{arp_do_donts}, we split each dataset's traffic in temporal order into 70\,\% training, 10\,\% validation, and 20\,\% held-out subsets.\footnote{Because the baselines (Lucid, Trident) load entire captures into memory for training, each attack capture is sampled to fit within given computational resources (80GB GPU RAM); sampling details in~\autoref{app:dataset_split_detail}.} Note that Kitsune and KnowML, being based on unsupervised models, are trained on benign traffic only, while Lucid and Trident, based on supervised models, are trained on both benign and attack traffic. 
Model thresholds are set to achieve an FPR of at most 1\% on the validation set.

\textbf{Prototype.} We implement \projectTitle as a Suricata plugin (source code in~\cite{repository}). We choose Suricata for its documented plugin interface and support for third-party integration via external APIs~\cite{suricata_plugin}, but also because it is widely deployed in industry~\cite{di2026beyond} and studied in the research community~\cite{fu2026idsforge,bajan2019methodology,apruzzese2017identifying,teuwen2025ruling}.
\projectTitle can be integrated to other signature engines by adapting the signature flow generator (\autoref{subsec:signature_flow}). 
Hyperparameters were set from the best performing (highest F1-score) configuration on the validation set (see~\autoref{app:hyperparameter_study}). Importantly: throughout our experiments, \takeaway{all rules generated via \projectTitle{} were correctly injected into Suricata} without any manual edit. This result confirms that \projectTitle{} yields rules that, syntactically, are ready to be deployed~into~NIDS~signature~engines (such as Suricata).

\textbf{Event-level Metrics.} We evaluate performance via common classification metrics (i.e., Precision and Recall) computed at the \textit{event level}---where an event is a single attack behavior (e.g., a sweep, an exploit attempt, or a flood). Such an aggregation is due to three reasons. First, our baseline NNIDS present granularities incompatible with each other (i.e., packets, flows, windows), while preprocessing and windowing differences can substantially affect NIDS comparisons~\cite{zhao2026first}. 
Second, event-level metrics are better suited to assess detection of semantically different behaviors. We do not aim to detect multiple, but similar, malicious occurrences: for instance, in the Mirai capture (\autoref{sec:case_study}), the TCP flood, malware download, and C\&C registration, are treated as three equal events, so one alert per phase detects the full attack. Packet-level metrics would let the TCP flood (which encompasses thousands of packets) dominate the performance score~\cite{hwang2022you}. 
Third, analysts do not triage individual samples (e.g., a single packet, or a single flow)~\cite{apruzzese2026sok} so raising repeated alerts would unnecessarily increase their workload~\cite{alertFatigueSurvey, vermeer2023alert}. Practically, an event is considered as detected if at least one alert is raised for it as in~\cite{geco}, and false positives are counted per alert.

\subsection{Effectiveness of \projectTitle's rules}\label{subsec:rule_eff}
\noindent
In order to objectively measure the effectiveness of \projectTitle's rules, we organize our assessment across three comparative evaluations. First, we compare \projectTitle{} against the baseline NNIDS (\autoref{subsubsec:nnids}), then against the automated rule generators (\autoref{subsubsec:automated}), and finally against the state-of-the-art and manually-engineered ET ruleset (\autoref{subsubsec:manual}).

\vspace{1mm}
\textbox{The purpose of \projectTitle{} is to generate rules that can be integrated into signature engines (confirmed by our prototype) and that match the detection performance of the ``teacher'' NNIDS. \projectTitle{} \textit{is not designed to ``outperform'' prior work}---though it can happen (\autoref{subsec:threat_model}).}

\begin{table*}[t]
\centering
\caption{\textbf{\projectTitle{} vs baseline NNIDS(\%).}
Comparison of the traffic triggered by NNIDS and \projectTitle.
Precision and Recall are reported as macro medians, with $[\min,\max]$.
The `Average' row is the arithmetic mean of the category medians.
No.~Alerts reports number of alerts raised by signature engine
in raw/unique format, where unique is triaged by SID; Avg.~No.~Alerts averages them over the categories.
Better medians (including ties) and unique alert counts are bold.
`--': not applicable (see text). NT denotes Non-Throughput attacks.}
\label{tab:rule_effectivness}

\begingroup
\footnotesize
\setlength{\tabcolsep}{1.5pt}
\renewcommand{\arraystretch}{1.10}

\resizebox{\textwidth}{!}{%
\begin{tabular}{@{}l@{\hspace{6pt}}l cc | cc | cc | cc @{}}
\toprule
\textbf{Category} & \textbf{Metric}
& \multicolumn{2}{c}{\makecell{\textbf{Kitsune}\\(Packet-level)}}
& \multicolumn{2}{c}{\makecell{\textbf{KnowML}\\(Packet-level)}}
& \multicolumn{2}{c}{\makecell{\textbf{Trident}\\(Flow-level)}}
& \multicolumn{2}{c}{\makecell{\textbf{Lucid}\\(Window-level)}} \\

\cmidrule(lr){3-4}
\cmidrule(lr){5-6}
\cmidrule(lr){7-8}
\cmidrule(lr){9-10}

& & \textbf{NNIDS} & \textbf{QS}
  & \textbf{NNIDS} & \textbf{QS}
  & \textbf{NNIDS} & \textbf{QS}
  & \textbf{NNIDS} & \textbf{QS} \\
\midrule

Brute Force & Precision
& \qstat{0.00}{0.00}{0.00} & --
& \qstat{55.69}{3.48}{77.53} & \qbest{93.75}{80.98}{94.09}
& \qbest{28.97}{0.37}{39.95} & \qstat{17.05}{0.00}{57.63}
& \qstat{35.98}{1.02}{39.36} & \qbest{95.01}{62.12}{99.12} \\

& Recall
& \qstat{0.00}{0.00}{0.00} & --
& \qstat{52.18}{4.87}{87.17} & \qbest{99.98}{55.30}{100.00}
& \qbest{100.00}{100.00}{100.00} & \qstat{55.30}{0.00}{91.99}
& \qbest{100.00}{100.00}{100.00} & \qstat{88.85}{57.19}{99.79} \\

& No.~Alerts
& -- & --
& $11.8\mathrm{K}$ & $8.24\mathrm{K}/\mathbf{312}$
& $284\mathrm{K}$ & $17.2\mathrm{K}/\mathbf{528}$
& $154\mathrm{K}$ & $21.1\mathrm{K}/\mathbf{232}$ \\
\midrule

\makecell[tl]{Volumetric\\DoS/DDoS} & Precision
& \qstat{99.90}{97.89}{99.99} & \qbest{99.99}{99.83}{100.00}
& \qstat{99.93}{97.10}{100.00} & \qbest{99.98}{98.91}{100.00}
& \qstat{99.95}{97.89}{100.00} & \qbest{99.99}{99.73}{100.00}
& \qstat{99.78}{97.66}{100.00} & \qbest{99.98}{98.94}{100.00} \\

& Recall
& \qbest{100.00}{98.74}{100.00} & \qstat{99.98}{98.70}{100.00}
& \qstat{99.97}{84.87}{100.00} & \qbest{99.98}{90.18}{100.00}
& \qbest{99.99}{99.55}{100.00} & \qstat{99.95}{84.12}{100.00}
& \qbest{99.99}{39.21}{100.00} & \qbest{99.99}{98.74}{100.00} \\

& No.~Alerts
& $3.99\mathrm{M}$ & $3.78\mathrm{M}/\mathbf{1.01K}$
& $2.82\mathrm{M}$ & $2.89\mathrm{M}/\mathbf{981}$
& $4.08\mathrm{M}$ & $3.07\mathrm{M}/\mathbf{952}$
& $3.86\mathrm{M}$ & $4.21\mathrm{M}/\mathbf{1.35K}$ \\
\midrule

NT & Precision
& \qstat{93.43}{84.58}{97.60} & \qbest{97.41}{87.60}{100.00}
& \qstat{82.81}{72.51}{99.77} & \qbest{99.24}{98.35}{99.94}
& \qstat{52.12}{27.63}{99.35} & \qbest{86.01}{74.07}{99.70}
& \qstat{40.94}{22.09}{98.76} & \qbest{99.48}{99.16}{99.78} \\

& Recall
& \qstat{85.72}{59.72}{100.00} & \qbest{99.99}{97.05}{100.00}
& \qbest{100.00}{98.80}{100.00} & \qstat{97.43}{59.72}{100.00}
& \qbest{100.00}{98.14}{100.00} & \qstat{99.79}{64.67}{100.00}
& \qbest{100.00}{100.00}{100.00} & \qstat{94.05}{79.02}{100.00} \\

& No.~Alerts
& $178\mathrm{K}$ & $332\mathrm{K}/\mathbf{443}$
& $184\mathrm{K}$ & $176\mathrm{K}/\mathbf{303}$
& $451\mathrm{K}$ & $154\mathrm{K}/\mathbf{993}$
& $540\mathrm{K}$ & $938\mathrm{K}/\mathbf{213}$ \\
\midrule

Botnet & Precision
& \qstat{99.91}{83.21}{100.00} & \qbest{99.95}{99.29}{99.98}
& \qbest{99.99}{99.97}{100.00} & \qstat{99.96}{99.85}{99.98}
& \qstat{99.91}{99.66}{99.98} & \qbest{99.96}{99.42}{99.98}
& \qstat{99.83}{99.51}{100.00} & \qbest{99.94}{99.33}{99.97} \\

& Recall
& \qstat{99.99}{99.85}{100.00} & \qbest{100.00}{99.87}{100.00}
& \qbest{100.00}{99.86}{100.00} & \qstat{99.99}{99.86}{100.00}
& \qbest{100.00}{99.98}{100.00} & \qstat{99.98}{73.68}{100.00}
& \qbest{100.00}{99.98}{100.00} & \qstat{99.98}{82.97}{100.00} \\

& No.~Alerts
& $1.37\mathrm{M}$ & $616\mathrm{K}/\mathbf{200}$
& $590\mathrm{K}$ & $342\mathrm{K}/\mathbf{157}$
& $1.38\mathrm{M}$ & $464\mathrm{K}/\mathbf{158}$
& $1.38\mathrm{M}$ & $344\mathrm{K}/\mathbf{234}$ \\
\midrule

Malware C\&C & Precision
& \qstat{99.54}{92.27}{99.97} & \qbest{99.67}{93.09}{99.97}
& \qbest{99.88}{98.55}{99.98} & \qstat{99.16}{73.97}{99.99}
& \qbest{99.96}{92.24}{99.98} & \qstat{99.80}{0.00}{99.99}
& \qbest{99.97}{95.18}{100.00} & \qstat{99.63}{81.46}{99.97} \\

& Recall
& \qstat{99.98}{49.91}{100.00} & \qbest{100.00}{95.40}{100.00}
& \qstat{99.99}{37.41}{100.00} & \qbest{100.00}{95.40}{100.00}
& \qbest{100.00}{100.00}{100.00} & \qstat{98.30}{0.00}{100.00}
& \qbest{100.00}{79.68}{100.00} & \qbest{100.00}{95.40}{100.00} \\

& No.~Alerts
& $693\mathrm{K}$ & $1.46\mathrm{M}/\mathbf{362}$
& $254\mathrm{K}$ & $806\mathrm{K}/\mathbf{307}$
& $1.03\mathrm{M}$ & $740\mathrm{K}/\mathbf{192}$
& $977\mathrm{K}$ & $266\mathrm{K}/\mathbf{404}$ \\

\midrule
\midrule

\makecell[tl]{\textbf{Average}} & Precision
& $98.19$ & $\mathbf{99.26}$
& $87.66$ & $\mathbf{98.42}$
& $76.18$ & $\mathbf{80.56}$
& $75.30$ & $\mathbf{98.81}$ \\

& Recall
& $96.42$ & $\mathbf{99.99}$
& $90.43$ & $\mathbf{99.47}$
& $\mathbf{100.00}$ & $90.66$
& $\mathbf{100.00}$ & $96.57$ \\

& No.~Alerts
& $1.56\mathrm{M}$ & $1.55\mathrm{M}/\mathbf{503}$
& $772\mathrm{K}$ & $845\mathrm{K}/\mathbf{412}$
& $1.44\mathrm{M}$ & $889\mathrm{K}/\mathbf{565}$
& $1.38\mathrm{M}$ & $1.16\mathrm{M}/\mathbf{487}$ \\

\bottomrule
\end{tabular}%
}
\endgroup
\end{table*}

\begin{figure}[t!]
  \centering
  \scalebox{1}{\includegraphics[width=1\linewidth]{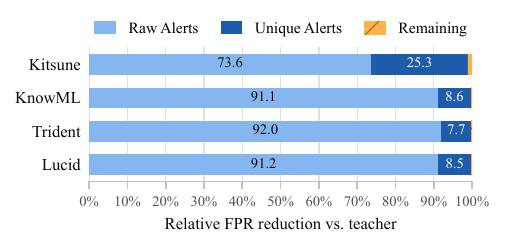}}%
\caption{\textbf{FPR Reduction.} Relative reduction in FPR of the generated rules compared with the teacher. Raw counts all FP alerts raised. Unique counts FP alerts after triaged by SID, so each count is a distinct pattern matched by a rule.}
    \label{fig:fpr_redu}
\end{figure}

\fabio{This was not mentioned in the metrics section in 'setup'. Also, ``Aggregate (macro) is the mean of the category medians'' is super confusing: didn't you just replace it with average of the columns?}
\xinfan{I added metric desc to subsections}

\subsubsection{\projectTitle{} vs baseline NNIDS}\label{subsubsec:nnids}

We want to study the extent to which the ``translation'' provided by \projectTitle{} matches, and possibly improves, the utility of the NNIDS from a detection standpoint.
\autoref{tab:rule_effectivness} reports, for each attack category, the median Precision and Recall over its captures, with $[\min,\max]$ giving the lowest and highest per-capture value. Aggregate (macro) is the mean of the category medians. Captures where the NNIDS detects no attack are excluded and marked with `--', as rules cannot be blamed for missing detections the NNIDS never made. (Our repository includes a more granular version of~\autoref{tab:rule_effectivness}). \takeaway{The key result is that, when the teacher is accurate, so is \projectTitle{}.} For instance, on Volumetric, Botnet, and C\&C traffic, the Precision and Recall of \projectTitle{} stay within 1\% of the teacher's in 11 of 12 category pairs. Where the teacher is noisy (Brute Force and NT), \projectTitle raises Precision in all but one case. On Lucid's NT traffic, for example, Precision climbs from 40.94\% to 99.48\% while losing only 6\% of Recall. In other words, Lucid detects every NT attack (Recall of 100\%), and the rules match 94.05\% of its detections. The exception is Trident on Brute Force, where both metrics drop. We traced this to the Brute Force capture's benign traffic, which includes several long-lived flows that Trident never saw during training and that it cannot tell apart from the attack, hence the rules distilled from Trident inherit this limitation. Notably, the rules distilled from KnowML and Lucid do not suffer from it in the same category, which shows that the outcome of \projectTitle depends on its teacher (\autoref{sec:discussion} discusses how teacher quality affects distillation).
To assess FPs, \autoref{tab:rule_effectivness} reports both raw alerts and unique alerts. \projectTitle's raw alert volumes are comparable to the teachers'; the number of raw alerts doesn't represent the units that experts have to investigate. 
In \autoref{sec:case_study} we show that the attack life cycle is  reconstructed by investigating only the unique alerts. Triaging by SID leaves only 157 to 1{,}350 unique alerts per category, 38 to 8{,}700 times fewer than the teacher's alerts. Note that teacher alerts are simply binary ``yes/no'', indicating whether the traffic is an attack, so they cannot be meaningfully grouped. Each unique \projectTitle alert also maps to a readable signature (\autoref{sec:case_study}). \autoref{fig:fpr_redu} narrows the comparison to FPs, reporting the share of the teacher's false positives that \projectTitle removes (relative FPR reduction): $1 - \mathrm{FPR}_{\mathrm{QS}}/\mathrm{FPR}_{\mathrm{T}}$. \takeaway{Our findings also show that \projectTitle always reduces false alerts, leading to reduced FPs.} On raw alerts, \projectTitle removes 73.6\% to 92.0\% of them; after triage by SID, it removes 98.9\% to 99.7\%, leaving analysts at most 1.1\% of the teacher's false positives to review. Overall, \projectTitle produces signature rules that approximate, and at times improve on, the detection performance of their teachers while giving analysts substantially fewer  alerts to investigate.

\begin{figure}[t!]
  \centering
  \scalebox{1}{\includegraphics[width=1\linewidth]{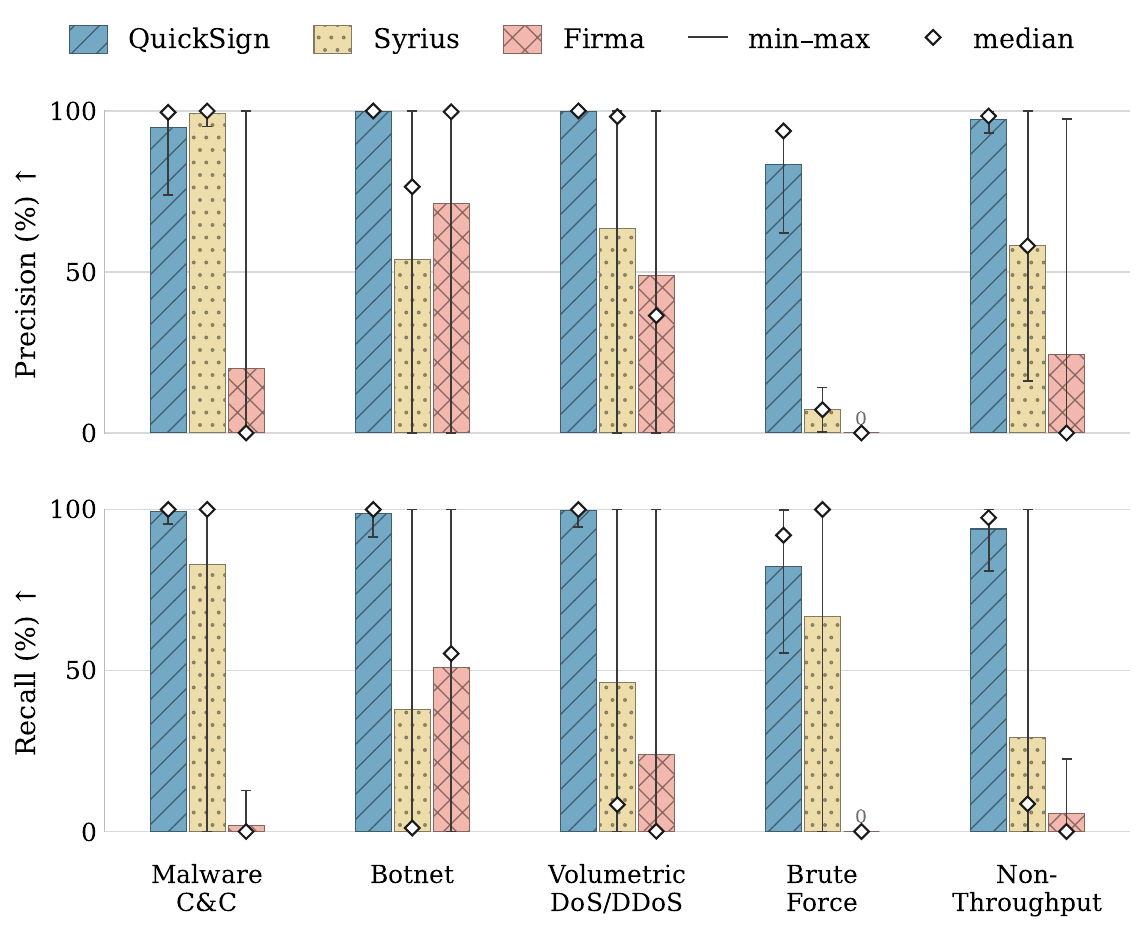}}%
\caption{\textbf{\projectTitle vs Automatic Rule Generation Frameworks.} Per-category Precision and Recall of rules generated by Firma, Syrius, and \projectTitle. Bars show the mean over the captures of each category (macro-average), diamonds the median, and whiskers the $[\min,\max]$. }
    \label{fig:comparative_study}
\end{figure}

\subsubsection{\projectTitle{} vs automated rule generators}\label{subsubsec:automated}
\autoref{fig:comparative_study} compares \projectTitle against automatic rule generation approaches and reports the Precision and Recall macro-averaged over the captures of each attack category (bars), with the median (diamonds) and $[\min,\max]$ (whiskers).\footnote{Since \projectTitle yields one result per attack capture (an instance of the category) per distilled student, we first take, per capture, the median over the students to obtain the measured metrics.} \takeaway{We find that \projectTitle achieves, on average, higher Recall and Precision than the considered  rule-generation baselines.} Indeed, averaged over the attack categories, the Recall and Precision of \projectTitle{} (resp., 94.8 and 95.1\%) are well-above those of Syrius (resp., 52.5\% and 56.4\%) and Firma (resp. 16.5\% and 32.9\%). \projectTitle{} is also ahead in every individual category on Recall, and in all but one on Precision: only on Malware C\&C Syrius reached a higher Precision (99.2 vs.\ 94.8\%), but at the cost of lower Recall (82.8 vs.\ 99.3\%). The two tools fail in different ways, Firma detects at most about half of the attacks in any category (Recall $\leq 51\%$) without high Precision either ($\leq 72\%$), whereas Syrius detects more attacks (Recall 29--83\%) but, outside Malware C\&C, at a Precision of only 7--64\%. Both derive rules from payload content, which cannot express the rate and connection behavior of these attacks, whereas \projectTitle's flow-level predicates can, explaining its superior performance.

\subsubsection{\projectTitle{} vs manually-engineered rules}\label{subsubsec:manual}
\begin{figure}[t!]
  \centering
  \scalebox{1}{\includegraphics[width=1\linewidth]{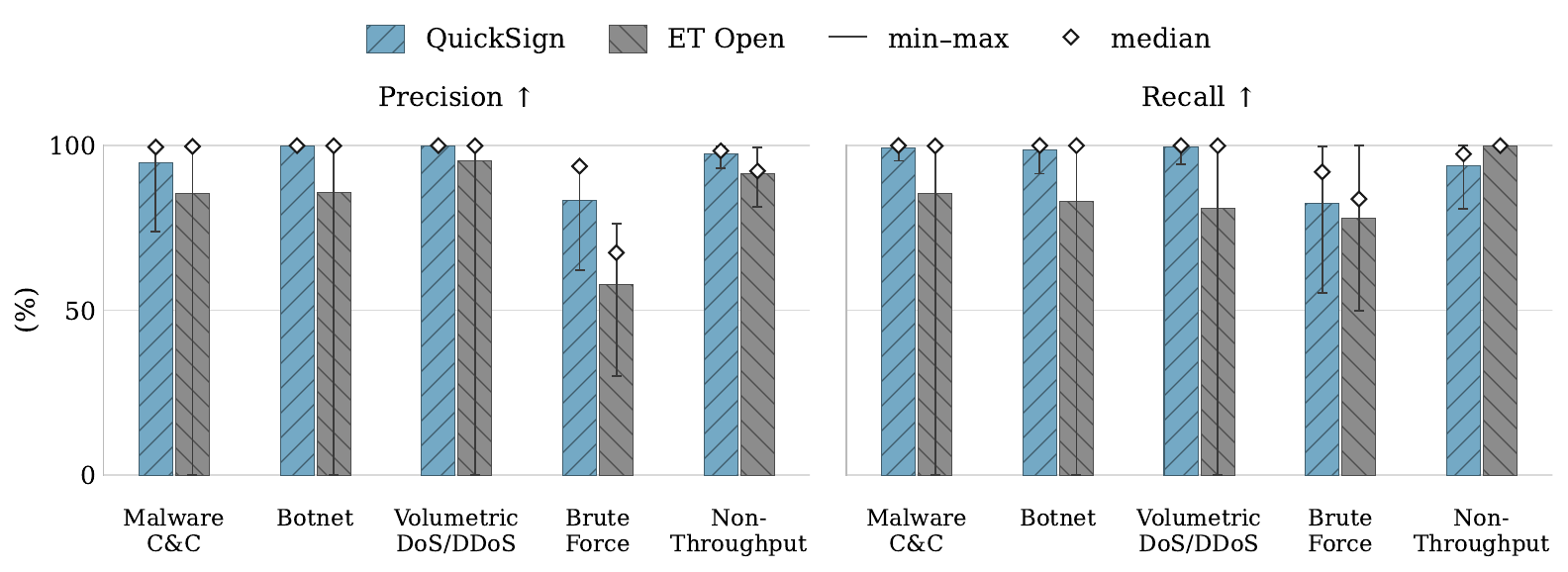}}%
\caption{\textbf{\projectTitle vs Manually Written Rules.} Per-category Precision and Recall for \projectTitle and expert-written Emerging Threats (ET) rules. Bars, diamonds, and whiskers as in \autoref{fig:comparative_study}.}
    \label{fig:et_comp}
\end{figure}

\autoref{fig:et_comp} compares \projectTitle against the manually written Emerging Threats Rules \cite{EmergingThreatsOpenRules}, considered  state-of-the-art. \projectTitle's automatically generated rules perform comparably or better, they achieve higher Precision in every category (mean 95.1 vs.\ 83.1\%) and higher Recall in four of the five (mean 94.8 vs.\ 85.5\%). Their Recall is lower only on Non-Throughput, by 6.0\%. The results demonstrate that, across the considered attacks, \takeaway{the rules automatically generated by \projectTitle{} are practically comparable to, or better than, rules handcrafted by human experts.}

\subsection{Ablating Knowledge Distillation}\label{subsec:ablation} 
\noindent
\projectTitle has its roots in the knowledge distillation technique. However, our rule model is a detector in its own right (\autoref{subsec:model_alignment}), so a legitimate concern is that the rules of \projectTitle reflect the rule model alone, and that the teacher is incidental. We address this concern with an ablation study, which separates what the rule model achieves on its own from what the teacher contributes, and investigates which of its components enables the knowledge ``transfer'' between the teacher and the student (rule) model.

\textbf{Hypothesis.} Recall that, in \autoref{subsec:model_alignment}, we hypothesized that knowledge transfer is enabled by extracting the teacher and student latent representations from the same \textit{origin}, namely the same packet $x_i$, so that the distillation loss compares what each model has learned from that packet.

\textbf{Test.} To test our hypothesis, we build the training objective one component at a time, yielding four configurations: 
\begin{itemize}[leftmargin=*]
    \item \textit{No KD} is the baseline, where the model is trained only on the task loss (\autoref{eq:task_loss}). 
    \item \textit{Random} adds the distillation objective with teacher latents drawn from Gaussian noise, testing whether the objective alone transfers knowledge. 
    \item \textit{Shuffle} uses the real teacher latents, permuted across packets, so the student sees the structure of the teacher's latent space without its per-packet  correspondence. 
    \item \textit{KD} restores this correspondence by pairing each student latent with the teacher latent of the same packet $x_i$ (trained with~\autoref{eq:alignment}).
\end{itemize}
Comparing consecutive configurations thus isolates the contribution of the objective, the latent structure, and the per-packet correspondence. For a fair comparison, all configurations distill the same pretrained student post-hoc with the same training budget and thresholding, so differences stem only from the distillation targets.

\textbf{Results.} \autoref{tab:kd_breakdown} reports the Precision and Recall of each configuration as the per-category median over the captures, averaged over the five attack categories. Shuffle and KD have one student per teacher, so each capture first takes the median over these students. KD achieves the highest Precision (98.33\%) and the highest Recall (97.88\%), and neither falls below 91.99\% in any category. Without guidance, No KD emits broad rules that also fire on benign traffic (1.19K deduplicated alerts per category), reaching a Recall of 91.45\% but a Precision of 77.19\%, which drops to 9.76\% on Brute Force. Random lowers the Recall to 64.24\%, as its objective acts as a regularizer rather than a source of knowledge. Its rules rarely fire and raise no alert on approximately 16\% of the samples across all datasets, so its Precision (92.37\%) only reflects the samples where they fire. Shuffle lowers the Recall further to 38.75\%. Hence, neither the objective nor the structure of the teacher's latent space alone transfers knowledge. Only anchoring each student latent to the teacher latent of the same packet $x_i$ (KD) yields rules that detect attacks across all categories. Such a finding is consistent with our hypothesis of \autoref{subsec:model_alignment}.

\begin{table}[t]
\centering
\caption{\textbf{Knowledge distillation breakdown (\%).}  Precision and Recall are the average over the five attack categories of the per-category median, with the $[\min,\max]$ of the category medians below. No.~Alerts gives the alerts per category, averaged over the categories, the raw count, followed by the unique count triaged by the SID.}
\label{tab:kd_breakdown}

\begingroup
\small
\setlength{\tabcolsep}{5pt}
\renewcommand{\arraystretch}{1.15}

\begin{tabular}{@{}l*{3}{c}@{}}
\toprule
\textbf{Method} & \textbf{Precision} & \textbf{Recall} & \makecell{\textbf{No.~Alerts (avg.)}} \\
\midrule
No KD & \qstat{77.19}{9.76}{99.99} & \qstat{91.45}{57.25}{100.00} & $2.51\mathrm{M}/\mathbf{1.19K}$ \\
Random & \qstat{92.37}{62.30}{99.98} & \qstat{64.24}{32.21}{96.86} & $399\mathrm{K}/\mathbf{91}$ \\
Shuffle & \qstat{89.43}{73.42}{99.96} & \qstat{38.75}{0.00}{71.53} & $477\mathrm{K}/\mathbf{153}$ \\
KD & \qbest{98.33}{93.75}{99.99} & \qbest{97.88}{91.99}{100.00} & $1.03\mathrm{M}/\mathbf{484}$ \\
\bottomrule
\end{tabular}
\endgroup
\end{table}

\section{Investigating Attacks with \projectTitle}\label{sec:case_study}
\noindent
Here, we show a case study of how \projectTitle can help security operators investigate attacks efficiently. 

\textbf{Setup.} We used our rules to interpret pcaps containing malicious traffic from the Aposemat IoT-23 dataset~\cite{aposmat_cicIot23}. Specifically, first, we generated a rule set from each pcap using the student model distilled from Kitsune. Second, we ran the generated rules against the pcap. Third, we listed the triggered rules from the resulting {\small \texttt{eve.json}} and triaged them by SID to identify the unique patterns that required investigation (\autoref{subsec:signature_ids}). Finally, we reconstructed the attack process by sorting the alerts and their corresponding rules by {\small \texttt{pcap\_cnt}}, the frame number of the packet that raised each alert. 

Note that for each rule below, the hex payloads are converted to ASCII and abbreviated.

\textbf{Case study: Mirai.}
Mirai is malware that infects embedded and Internet of Things (IoT) devices and joins them to a botnet that carries out DDoS attacks~\cite{mirai}. The Mirai capture holds the complete 24 hours of traffic from a device infected with it and shows the life of a bot, from malware download to the flooding activities leading to DoS-ing a given target. Practically, the attack works as follows: 
(1)~The infected device downloads the Mirai malware from a C\&C server. 
(2)~It then acts as a bot, specifically, it connects to a C\&C server and waits. 
(3)~When the attacker gives a command, the bot floods the host named in the command with packets. Note that the bot is controlled over IRC, meaning, it joins a channel on the C\&C server and receives every message that the attacker posts there. 
The core of the attack is a ``flood'' command. A command names the type of flood, the address and port of the victim and the duration in seconds. Three types of flood occur: SYN, segments with the SYN, PSH, ACK and URG flags set at once (XMAS), and UDP datagrams. In what follows, we describe the entire triaging process enabled by \projectTitle{} to dissect the malicious activities related to Mirai in the pcap we considered.

\vspace{0.3em}

\noindent\textit{Step 1: Malware download.} The first triggered rule matches the request that starts a download, specifically, a TCP segment to port 80 with the PSH and ACK flags set, carrying 64 to 511 bytes of payload that begins with \texttt{GET /}, from a client with a window size of 457. The infected device sends this request to fetch the malware from the C\&C server.

\begin{center}
\fcolorbox{black}{gray!10}{%
  \parbox{0.9\linewidth}{%
\texttt{\small [sid: 4000061] tcp any any -> any 80;\newline
tcp.flags:PA; dsize:64<>511;\newline
window:457;  tos:0;\newline
flow:established,to\_server;\newline
content:''GET /''; offset:0;\newline
threshold: track by\_flow, count 1, seconds 48984}
  }
}
\end{center}
The generated rule matches a common pattern ({\small \texttt{GET /}} to port 80); what makes it specific is the uncommon value of the window size, a TCP header field whose value is set by the operating system, and can differ between devices. The rule triggers once for each malware download in the capture, and for no other packet (none of the benign {\small \texttt{GET /}} requests in the dataset trigger it).

\vspace{0.3em}
\noindent\textit{Step 2: C\&C registration.} The triggered rule matches a ``{\small \texttt{PING :}}" message, which is part of the login challenge the bot must answer to complete its registration with the C\&C.

\begin{center}
\fcolorbox{black}{gray!10}{%
  \parbox{0.9\linewidth}{%
\texttt{\small [sid: 4000114] tcp any 6667 -> any any;\newline
tcp.flags:PA; dsize:1<>63; window:181;\newline
tos:164; flow:established,to\_client;\newline
content:''PING :''; offset:0;\newline
content:''|0d 0a|''; offset:14;\newline
threshold: track by\_dst, count 7, seconds 55}
  }
}
\end{center}

\vspace{0.3em}
\noindent\textit{Step 3a. SYN flood.} The matched rule detects a burst of packets (19,030/m) with the SYN flag set (i.e., a SYN flood).
\begin{center}
\fcolorbox{black}{gray!10}{%
  \parbox{0.9\linewidth}{%
\texttt{\small [sid: 4000039] tcp any any -> any 63798;\newline
tcp.flags:S; dsize:0; window:65279;\newline
flow:not\_established,to\_server;\newline
threshold: track by\_dst, count 19030, seconds 60}
  }
}
\end{center}

\vspace{0.3em}
\noindent\textit{Step 3b: XMAS flood.} The triggered rule matches a flood variant in which packets set the SYN, PSH, ACK, and URG flags at once (XMAS) rather than SYN alone, arriving in a burst of 7,089 packets in 54\,s.

\begin{center}
\fcolorbox{black}{gray!10}{%
  \parbox{0.9\linewidth}{%
\texttt{\small [sid: 4000001] tcp any any -> any 80;\newline
tcp.flags:SPAU; dsize:1024; window:65279;\newline
flow:not\_established,to\_server;\newline
content:''|00 00 00 ... 00 00\newline
\hspace*{1.5em}52 76 02 00 ec 7a cc be ...\newline
\hspace*{1.5em}50 00 00 00 1e 00 00 00 20 00 00 00\newline
\hspace*{1.5em}... 7b 3b d1 b9 ...|''; depth:1024;\newline
threshold: track by\_flow, count 7089, seconds 54}
  }
}
\end{center}

\vspace{0.3em}
\noindent\textit{Step 3c: UDP flood.} A generated rule triggers on a burst of UDP datagrams (9,222/m), indicating that UDP flooding is one of the bot's flooding strategies.
\begin{center}
\fcolorbox{black}{gray!10}{%
  \parbox{0.9\linewidth}{%
\texttt{\small [sid: 4000009] udp any any -> any 5376;\newline
dsize:4096; flow:to\_server;\newline
threshold: track by\_dst, count 9222, seconds 60}
  }
}
\end{center}

\textbf{Takeaway.} The signature rules shown above were produced by \projectTitle{}, using Kitsune~\cite{mirsky2018kitsune} as the teacher. This case study shows that, while Kitsune would merely produce an anomaly score, \projectTitle enables to produce semantically-correct rules that describe the various steps of the attack in a format understandable by humans. We provide additional case studies in our repository~\autoref{app:case_studies}.

\section{Discussion, Limitations \& Future Work}\label{sec:discussion}
\vspace{0.3em}

\textbf{Considerations on Knowledge Distillation.} Perfect knowledge distillation is unattainable in practice~\cite{huh2024platonic}. The ability of a student to transfer knowledge from a teacher depends on how much information the two feature spaces ($x_S, x_T$ in \autoref{fig:kd_process}) share, so distillation grows harder as the spaces diverge. Hence, discrepancies in the ``translation'' are due to this intrinsic limitation of knowledge distillation. 
Nonetheless, a distilled student inherits its teacher's properties~\cite{ojha2023knowledge, cho2019efficacy}, so the benefit of distillation to rule generation is bounded by the teacher's quality. A poor teacher can pass its limitations to the student, as we observe for Brute Force in \autoref{sec:eval}. In these cases, the poor performance is due to the teacher---and not due to \projectTitle{}.

\textbf{On Model-to-Rule Conversion.} A rule cannot reproduce the deployed model's decisions exactly---which is why we do not claim that the rules produced by \projectTitle{} captures the expressiveness of a learned decision function (which are notoriously hard to interpret). The model's decision function is a non-linear combination of many features learned in a latent space, whereas a signature rule is a conjunction of rule predicates (\autoref{subsec:signature_ids}). \projectTitle therefore approximates the NN model (i.e., the teacher NNIDS) with a rule, and our empirical results (\autoref{subsec:rule_eff}) show the approximation preserves the practical utility of the teacher~NN.

\textbf{Managing Rules in Deployment.} 
We showed how NNIDS decisions on attack traces can be converted into rules, where a single trace may yield multiple rules. We evaluated the set of rules generated for each trace separately from those of other traces, both on that trace and on
benign traffic to measure their false positives. This per-trace evaluation was a deliberate design choice \textit{to fairly test the effectiveness of} \projectTitle{}: our choice ensures that a match is caused by the rules encoding that specific NNIDS decision, rather than by a rule derived from a different trace happening to fire on it. Under this setting, \projectTitle{} outperforms existing approaches and achieves performance comparable to human-written rules. The natural next step is to move from a per-trace assessment to a single and continuously updated ruleset, with the rules generated by \projectTitle{} being periodically added to the existing ruleset---potentially after updating the teacher NNIDS (e.g., to mitigate concept drift~\cite{insomnia,apruzzese2024adversarial}). These decisions, however, must be taken by accounting for the specific operational contexts.

\section{Conclusions}
\noindent
This work proposed \projectTitle, an automated framework that \textit{operationalizes} the utility of NNs for NIDS (NNIDS) by generating signature rules that mimic the classification decisions of a NNIDS. Our experiments show that the rules generated by \projectTitle match, or even improve, the detection performance of established NNIDS. We showed that \projectTitle outperforms existing rule-generation approaches and that its rules are comparable to those written by human experts on the tested subset of attacks. All of this is achieved without modifying the deployed NNIDS and without restrictive assumptions on its feature space or neural network architecture, showing the adaptability of our approach to a wide range of NNIDS. 
Together, these results take a step towards making NNIDS research more practical.

\section*{Acknowledgments}
This work was supported by: the UKRI Centre for Doctoral Training in Safe and Trusted Artificial Intelligence (EP/S023356/1), the UK EPSRC Grant no. EP/X015971/2, a Google Academic Research Award (GARA), Google ASPIRE awards, and an unrestricted gift from the Microsoft EXTRA program.

\bibliographystyle{IEEEtran}
\bibliography{sample}

\appendices

\section{Generative AI Usage Considerations}
Generative AI was used for editorial purposes in this manuscript, and all outputs were inspected by the authors to ensure accuracy and originality. We also used generative AI for coding assistance, and the authors independently verified all generated code.

\section{Ethics Considerations}
This research was conducted ethically, guided by the principles of the Menlo Report: Beneficence, Respect for Persons, Justice, and Respect for Law and Public Interest. We identified the primary stakeholders as SOC analysts, end users of protected networks, the research community, and potential adversaries. Our work benefits defenders by offloading manual rule-writing effort and explaining opaque deep learning outputs in interpretable signature rules.
All experiments were performed on publicly available benchmark datasets that were acquired ethically, contain no personally identifiable information, and involved no human subjects. The Suricata plugin builds upon the open-source platform released under the GNU General Public License. 
We acknowledge that adversaries could study published rules to craft evasion strategies; however, this risk is inherent to all defensive security research, and the benefit to defenders substantially outweighs this concern. Based on this analysis, we concluded that proceeding with and publishing this research is ethical.

\section{Open Science}\label{app:open_science}
Our source code is available at: \url{https://github.com/bowl-of-porrige/QuickSign} (i.e.,~\cite{repository}).

\section{Hyperparameter Study and Runtime}\label{app:hyperparameter_study}
\noindent
We examine how much \projectTitle depends on the tuning of its key hyperparameters. 
 
This is helpful to assess its practical robustness and to justify the values used in our experiments.
We first examine the bottleneck dimension $m_S$ of $S_i \in \mathbb{R}^{m_S}$ (\autoref{subsec:notation}, \autoref{subsec:model_alignment}), and then we examine $\alpha$. 

We run all experiments on the validation set of the (fixed) CICIDS2017 dataset~\cite{trobleshooting, cic_17_18_ids_dataset} as a representative example to limit experimental costs. We also report on runtime.

\begin{figure}[t!]
\centering
\begin{subfigure}[t]{0.49\columnwidth}
  \centering
  \includegraphics[width=\linewidth]{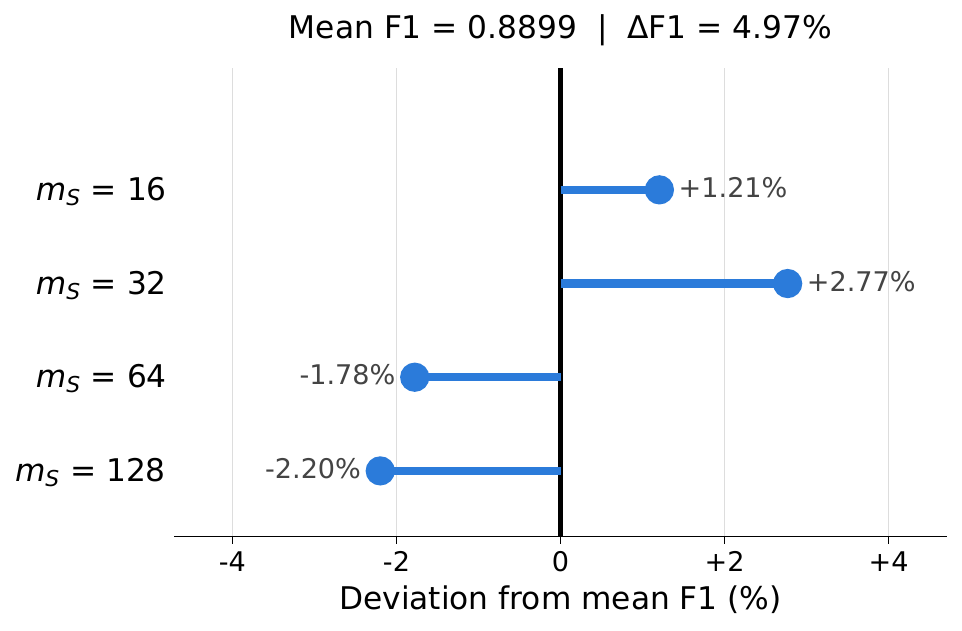}
\caption{\textbf{Bottleneck dimension $m_S$.} Deviation from mean F1-score for $m_S \in \{16,32,64,128\}$.}
  \label{fig:hyperparam_kd}
\end{subfigure}
\hfill
\begin{subfigure}[t]{0.475\columnwidth}
  \centering
  \includegraphics[width=\linewidth]{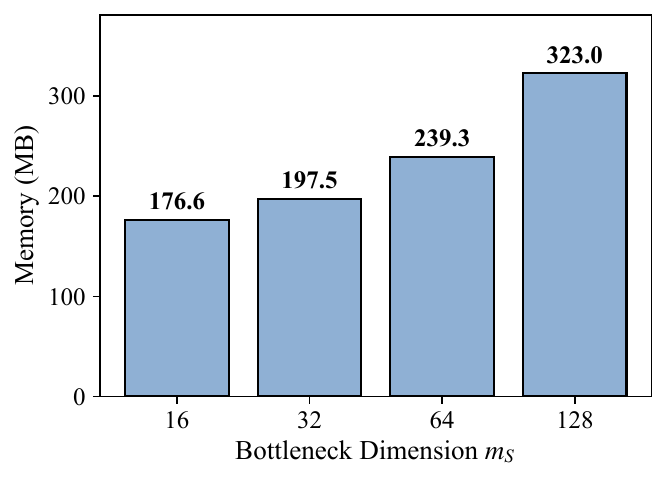}
  \caption{\textbf{Training memory footprint across different $m_S$}. Memory is presented in MB.}
  \label{fig:memory}
\end{subfigure}

\vspace{1em}

\begin{subfigure}[t]{0.49\columnwidth}
  \centering
  \includegraphics[width=\linewidth]{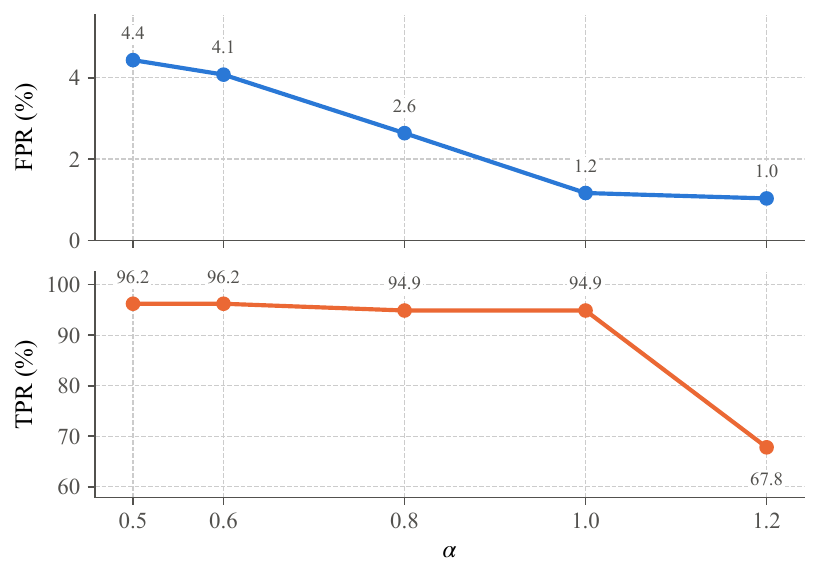}
\caption{\textbf{Rule threshold $\alpha$.} FPR (top) and TPR (bottom)
for $\alpha \in [0.5, 1.2]$.}
  \label{fig:threshold_sensitivity_rule}
\end{subfigure}
\hfill
\begin{subfigure}[t]{0.475\columnwidth}
  \centering
  \includegraphics[width=\linewidth]{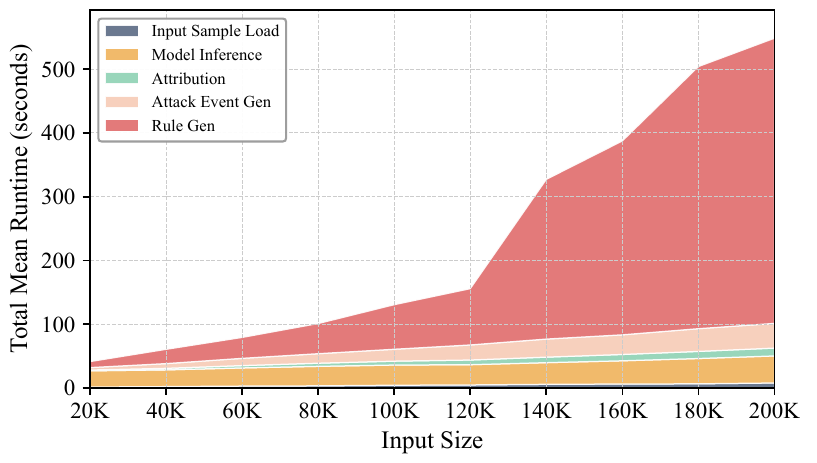}
\caption{\textbf{Runtime by pipeline stage} for 20K--200K input packets,
worst case (every input converted to a rule), mean of five cold-start runs.}
  \label{fig:runtime}
\end{subfigure}

\caption{\textbf{Hyperparameter and Efficiency Analysis.}}
\label{fig:all_hyperparams}
\end{figure}

\textbf{Are ``larger'' student models better?} The bottleneck dimension $m_S$ sets the size of the rule-model representation projected onto the deployed model (\autoref{subsec:model_alignment}). We vary $m_S \in \{16, 32, 64, 128\}$ to test whether a larger student model yields better results (F1 score, which is the harmonic mean of the Precision and Recall). 
Across  $m_S \in \{16, 32, 64, 128\}$ the F1-score varies by $<5 \%$ (\autoref{fig:hyperparam_kd}); with $m_S=16$ and 32 it lies above the mean ($+1.2$, $+2.8$), whereas with $m_S=64$ and $128$ the F1 is below the mean ($-1.8$, $-2.2$).

We can hence conclude that a small student model suffices. Such an outcome justifies our choice of using $m_S=32$ in our experiments (\autoref{subsec:rule_eff}), whose training memory footprint is 197.5\,MB (\autoref{fig:memory}).
    
\textbf{Setting the TPR--FPR threshold for generating rules.} The parameter $\alpha$ sets the count threshold of a rule as a multiple of the highest occurrence of an identified pattern in the event (\autoref{subsec:attack_story}); $\alpha=1$ reproduces that count exactly. \autoref{fig:threshold_sensitivity_rule} shows the trade-off: raising $\alpha$ from 0.5 to 1 lowers the FPR from 4.4\% to 1.2\% while the TPR drops only from 96.2\% to 94.9\%; at $\alpha=1.2$ the threshold exceeds the observed count and the TPR collapses to 67.8\% for a 0.2 \% FPR gain. Hence, we use $\alpha=1$ in the effectiveness evaluation (\autoref{subsec:rule_eff}).  

\textbf{Impact on operational runtime.} \autoref{fig:runtime} reports end-to-end runtime in a worst-case configuration, and every input is converted into a candidate rule, single-threaded, averaged over 5 cold-start runs, following the benchmarking recommendations of~\cite{van2018benchmarking}. Runtime grows from $\approx$40\,s at 20K packets to $\approx$550\,s at 200K and is dominated by rule generation; inference, attribution and event grouping together stay below $\approx$100\,s. Since 20K packets correspond to roughly 186\,s of traffic, \projectTitle{} generates rules 3--5$\times$ faster than the traffic arrives, even in the worst case. As a result, the rules for any traffic window are ready well before the next window of the same length has finished arriving. Rule generation therefore remains efficient. 

\section{Attack Investigation Case Studies}\label{app:case_studies}

\subsection{Muhstik} 
Muhstik is a variant of the Tsunami botnet that is controlled over Internet Relay Chat (IRC) and scans for SSH servers with weak passwords~\cite{Sanmillan2018Muhstik, NetlabMuhstik}. The capture holds the first 15 hours of traffic from a device infected with Muhstik and shows how the bot receives its orders and tries to break into SSH servers. The attack works as follows. The infected device, the bot, joins a channel on an IRC server. A command posted in this channel names an address range; the bot then scans this range for hosts that accept connections on the SSH port (TCP port 22) and tries to log in to them. Note that such a login can only succeed where a weak password is in use, because the bot has to guess the password~\cite{Sanmillan2018Muhstik, NetlabMuhstik}. The bot registers (the bot is already infected and logs in to the C\&C server) on the IRC server with the user name \texttt{muhstik} and joins the channel \texttt{\#a925d765}. The command \mbox{\texttt{!* SSH 121 ...}} in this channel starts a sweep of the addresses that begin with 121, and later commands start sweeps of other ranges. When a server answers, the bot opens one short SSH session after the other. The logins inside these sessions are encrypted, so the capture does not show whether one of them succeeds.

\vspace{0.3em}
\noindent\textit{Step 1. C\&C registration.} The first triggered rule matches the first message of the bot on a connection to its C\&C server, a segment to TCP port 2407 with the PSH and ACK flags and a window size of 457, whose payload begins with the 78 bytes shown below. These bytes are the IRC registration of the bot. The \texttt{NICK} line holds its nickname, and the \texttt{USER} line holds the user name \texttt{muhstik} and the real name \texttt{muhstik-11052018}, so the rule carries the keyword after which the botnet is named~\cite{Sanmillan2018Muhstik, NetlabMuhstik}.

\begin{center}
\fcolorbox{black}{gray!10}{%
  \parbox{0.9\linewidth}{%
\texttt{\small [sid: 4000041] tcp any any -> any 2407;\newline
tcp.flags:PA; dsize:64<>511; window:457;\newline
flow:established,to\_server;\newline
content:''NICK A5|1|5358668|black-pe\newline
\hspace*{1.5em}USER muhstik localhost localhost\newline
\hspace*{1.5em}:muhstik-11052018'';\newline
threshold: track by\_dst, count 1, seconds 60}
  }
}
\end{center}

\vspace{0.3em}
\noindent\textit{Step 2. SSH sweep.} The rule triggered repeatedly probes the SSH port and generates an alert when one source sends 158 of them within 60 seconds. Each probe is a SYN packet to TCP port 22 with an empty payload and a window size of 29200. The sweep rule is triggered one second after the command \mbox{\texttt{!* SSH 121 ...}} rule (after the C\&C registration), and all its probes go to addresses that begin with 121.

\begin{center}
\fcolorbox{black}{gray!10}{%
  \parbox{0.9\linewidth}{%
\texttt{\small [sid: 4000064] tcp any any -> any 22;\newline
tcp.flags:S; dsize:0; window:29200;\newline
flow:not\_established,to\_server;\newline
threshold: track by\_src, count 158, seconds 60}
  }
}
\end{center}

\vspace{0.3em}
\noindent\textit{Step 3. A target answers.} The matched rule after the sweep describes a reply of a scanned host that runs an SSH server (a host whose password the bot will try to guess), a SYN-ACK from TCP port 22 with an empty payload, with which the host accepts the connection.

\begin{center}
\fcolorbox{black}{gray!10}{%
  \parbox{0.9\linewidth}{%
\texttt{\small [sid: 4000126] tcp any 22 -> any any;\newline
tcp.flags:SA; dsize:0;\newline
flow:not\_established,to\_client;\newline
threshold: track by\_flow, count 1, seconds 2546}
  }
}
\end{center}

\vspace{0.3em}
\noindent\textit{Step 4. Password guessing.} The last triggered rule matches the message an SSH server sends to open a session's key exchange, which signals the start of password guessing. The guessing itself is not visible because the traffic is encrypted. This guessing process repeats six times per minute.

\begin{center}
\fcolorbox{black}{gray!10}{%
  \parbox{0.9\linewidth}{%
\texttt{\small [sid: 4000068] tcp any 22 -> any any;\newline
tcp.flags:A; dsize:512<>1459; window:227;\newline
flow:established,to\_client;\newline
content:''|00 00 06|''; offset:0; depth:3;\newline
content:''|00 00 00 d4|\newline
\hspace*{1.5em}curve25519-sha256@libssh.org,\newline
\hspace*{1.5em}ecdh-sha2-nistp256, ...\newline
\hspace*{1.5em}diffie-hellman-group14-sha1,\newline
\hspace*{1.5em}diffie-hellman-group1-sha1\newline
\hspace*{1.5em}|00 00 00|''; offset:22; depth:219;\newline
content:''ssh-rsa,''; offset:242; depth:8;\newline
threshold: track by\_src, count 6, seconds 60}
  }
}
\end{center}

\subsection{Gafgyt}
Gafgyt also known as Bashlite, is a malware that infects Linux-based IoT devices and uses them for Distributed Denial-of-Service (DDoS) attacks~\cite{gagfyt}. The capture holds the first 100 minutes of traffic from a device infected with it and shows how the device receives an order and starts a flood. The attack works as follows. The infected device, the bot, connects to its Command-and-Control (C\&C) server and reports itself. The server keeps the connection, checks that the bot is still there, and  sends a command that names a victim. The bot then floods the victim with UDP datagrams. Note that the server gives its orders in plain text over an unencrypted TCP connection, which is why they can be read in the capture. Three hosts take part in the capture. The core of the attack is a one-line command \texttt{!* UDP 68.206.48.206 80 3000 32 1 1} that starts the flood to the victim. 

\vspace{0.3em}
\noindent\textit{Step 1. Bot check-in.} The triggered rule matches the message with which the bot reports itself to the C\&C server, which is a 518-byte segment to TCP port 17769 whose payload is a text banner. The banner names the build of the bot (\texttt{ARM4T}), the address of the infected device, the bot version (\texttt{Arbiter 1.0}) and the operating system, so the rule recognises this bot by its own description. In the box, the dots stand for terminal colour codes and for the other lines of the banner.

\begin{center}
\fcolorbox{black}{gray!10}{%
  \parbox{0.9\linewidth}{%
\texttt{\small [sid: 4000030] tcp any any -> any 17769;\newline
tcp.flags:PA; dsize:518; window:457;\newline
flow:established,to\_server;\newline
content:''...\newline
\hspace*{1.5em}Build: ... ARM4T ...\newline
\hspace*{1.5em}IP: ... 192.168.1.195 ...\newline
\hspace*{1.5em}Bot Version: ... Arbiter 1.0 ...\newline
\hspace*{1.5em}Endian Type: ... LITTLE\_ENDIAN ...\newline
\hspace*{1.5em}Specific OS: ... Raspbian GNU/Linux\newline
\hspace*{1.5em}9.8 (stretch) ...\newline
\hspace*{1.5em}Type of OS: ... Debian/Ubuntu Based\newline
\hspace*{1.5em}...''; depth:518;\newline
threshold: track by\_flow, count 1, seconds 4625}
  }
}
\end{center}

\vspace{0.3em}
\noindent\textit{Step 2. Heartbeat.} The next triggered rule matches the answer of the bot to the keep-alive of the C\&C server, which is a five-byte segment to TCP port 17769 that holds \texttt{PONG}. 

\begin{center}
\fcolorbox{black}{gray!10}{%
  \parbox{0.9\linewidth}{%
\texttt{\small [sid: 4000034] tcp any any -> any 17769;\newline
tcp.flags:PA; dsize:5; window:457;\newline
flow:established,to\_server;\newline
content:''PONG''; offset:0;\newline
threshold: track by\_flow, count 77, seconds 4625}
  }
}
\end{center}

\vspace{0.3em}
\noindent\textit{Step 3. UDP flood.} The last triggered rule matches a burst of UDP datagrams (98,126/59s), which corresponds to Gafgyt's flooding stage.

\begin{center}
\fcolorbox{black}{gray!10}{%
  \parbox{0.9\linewidth}{%
\texttt{\small [sid: 4000016] udp any any -> any 80;\newline
dsize:1; flow:to\_server;\newline
threshold: track by\_dst, count 98126, seconds 59}
  }
}
\end{center}

\subsection{Okiru} 
Okiru is a malware that infects Internet of Things (IoT) devices and joins them to a botnet~\cite{nhs_okiru}. The examined capture holds the first 21 minutes of traffic from a device infected with Okiru and shows how the malware tries to spread to other devices. The attack works as follows. The infected device, the bot, scans the internet for devices that accept connections on TCP port 37215, and sends an exploit to the one device that does.
Note that the sweep is done on port 37215 because it serves Universal Plug and Play (UPnP) service and TR-064 interface on Huawei HG532 home gateway routers through which the Remote Code Execution (RCE) is permitted (CVE-2017-17215) \cite{huawei_rce_vulnerability, okiru_blog}. The core of the attack is a command injection. The bot sends the victim a UPnP \texttt{Upgrade} request in which one field holds a shell command instead of a URL. The command downloads a binary from the C\&C address and runs it, so that a vulnerable device becomes a bot itself.

\vspace{0.3em}
\noindent\textit{Step 1. Stateless sweep.}
The generated and triggered rule detects repeated probes and generates an alert when 560 of them are observed within 6 seconds. Each probe is a SYN packet with an empty payload and a window size of 4100. 

\begin{center}
\fcolorbox{black}{gray!10}{%
  \parbox{0.9\linewidth}{%
\texttt{\small [sid: 4000025] tcp any any -> any 37215;\newline
tcp.flags:S; dsize:0; window:41001;\newline
flow:not\_established,to\_server;\newline
threshold: track by\_src, count 560, seconds 6;}
  }
}
\end{center}

\vspace{0.3em}
\noindent\textit{Step 2. A target answers.} The victim host (the host to be infected) replies  with a SYN-ACK to accept the connection.

\begin{center}
\fcolorbox{black}{gray!10}{%
  \parbox{0.9\linewidth}{%
\texttt{\small [sid: 4000004] tcp any 37215 -> any any;\newline
tcp.flags:SA; dsize:0; window:16384;\newline
flow:not\_established,to\_client
threshold track by\_dst, count 1, seconds 59;}
  }
}
\end{center}

\vspace{0.3em}

\noindent\textit{Step 3. Exploit.}
The triggered rule matches traffic to TCP destination port 37215, where remote code execution is possible~\cite{okiru_blog, NVD_CVE_2025_24013}.
The matched request is a \texttt{POST} upgrade request with its \texttt{Request URI} set to \texttt{/ctrlt/DeviceUpgrade\_1}, and it carries digest credentials for the user \texttt{dslf-config}. The \texttt{NewStatusURL} field contains a command wrapped in \texttt{\$(...)} that uses BusyBox to download \texttt{/sister/mips} from 185.130.215.13, make it executable, and run it.

\begin{center}
\fcolorbox{black}{gray!10}{%
  \parbox{0.9\linewidth}{%
\texttt{\small [sid: 4000015] tcp any any -> any 37215;\newline
tcp.flags:FPA; dsize:816; window:229;\newline
flow:established,to\_server;\newline
content:''POST /ctrlt/DeviceUpgrade\_1\newline
\hspace*{1.5em}HTTP/1.1\newline
\hspace*{1.5em}Content-Length: 430\newline
\hspace*{1.5em}Connection: keep-alive\newline
\hspace*{1.5em}Accept: */*\newline
\hspace*{1.5em}Authorization: Digest\newline
\hspace*{1.5em}username="dslf-config",\newline
\hspace*{1.5em}realm="HuaweiHomeGateway", ...\newline
\newline
\hspace*{1.5em}<?xml version="1.0" ?>\newline
\hspace*{1.5em}<s:Envelope ...><s:Body><u:Upgrade\newline
\hspace*{1.5em}xmlns:u="urn:schemas-upnp-org:\newline
\hspace*{1.5em}service:WANPPPConnection:1">\newline
\hspace*{1.5em}<NewStatusURL>\$(/bin/busybox wget\newline
\hspace*{1.5em}-g 185.130.215.13 -l /tmp/ooj\newline
\hspace*{1.5em}-r /sister/mips; /bin/busybox\newline
\hspace*{1.5em}chmod 777 * /tmp/ooj;\newline
\hspace*{1.5em}/tmp/ooj huawei)</NewStatusURL>\newline
\hspace*{1.5em}<NewDownloadURL>\$(echo\newline
\hspace*{1.5em}HUAWEIUPNP)</NewDownloadURL>\newline
\hspace*{1.5em}</u:Upgrade></s:Body>\newline
\hspace*{1.5em}</s:Envelope>'';\newline
threshold: track by\_flow, count 2, seconds 104;}
  }
}
\end{center}

\section{Choice of Distillation Layer}\label{app:layer_choice}
We distill from intermediate rather than early or output layers. Early layers
function as general-purpose feature extractors, capturing low-level patterns
that transfer across tasks but lack domain-specific abstraction~\cite{lenc2015understanding}.
Output layers encode task-specific logits used for decision-making, discarding
information not directly relevant to the training objective~\cite{hintonKD,
contrastiveKD}. Prior work has established that intermediate layers encode richer
semantic structure, retaining abstract representations of learned regularities
before task-specific compression occurs~\cite{Fitnet, gupta2016cross}. This choice
ensures we extract the teacher's perceptual abstractions.

\subsection{Extracting Latent Representations}\label{app:extracting_latent}
This section describes our method for extracting latent representations from each target model's intermediate layers. Based on prior work~\cite{gupta2016cross, lenc2015understanding}, we extract representations from a middle layer of each model and process them according to its architecture. Since our student operates on individual packets, each teacher's representation is mapped to one latent vector per benign packet.

\vspace{0.3em}
\noindent\textbf{Kitsune~\cite{mirsky2018kitsune}:} Kitsune employs an ensemble of denoising autoencoders (DAEs) that jointly contribute to anomaly detection. Each DAE follows the architecture: $\text{Encoding layer} \rightarrow \text{Hidden layer (bottleneck)} \rightarrow \text{Decoding layer}$ and operates on its own disjoint subset of Kitsune's $100$ per-packet AfterImage features, while a final output-layer DAE scores the vector of the ensemble's reconstruction errors. To obtain a unified latent representation, we extract the hidden-layer activations of each DAE in the ensemble, $\mathbf{h}_d = \sigma(\mathbf{W}_d\tilde{\mathbf{x}}_d + \mathbf{b}_d)$, where $\tilde{\mathbf{x}}_d$ is the feature subset of DAE $d$ after the min--max normalization fixed during training, and concatenate them. We exclude the output-layer DAE, since it encodes reconstruction errors rather than traffic features.

Since different DAEs have hidden layers of varying dimensions (e.g., on Aposemat IoT-23~\cite{aposmat_cicIot23} the eight DAEs have between $1$ and $11$ hidden units) and encode disjoint feature subsets, position $i$ of $\text{DAE}_1$ and position $i$ of $\text{DAE}_2$ carry unrelated information, so averaging them position-wise would mix unrelated features. We therefore keep each hidden unit as a separate coordinate. Formally, for an ensemble of $M$ DAEs, we compute:
\begin{equation}
\mathbf{z}_{\mathrm{unified}} = \big[\mathbf{h}_1;\,\ldots;\,\mathbf{h}_M\big] \in \mathbb{R}^{\sum_{d=1}^{M} m_d}
\end{equation}
where $m_d = \lceil 0.25\, n_d \rceil$ is the hidden width of DAE $d$ over its $n_d$ input features. Across our datasets, $M$ ranges from $7$ to $9$, yielding a $29$- to $30$-dimensional latent vector per packet.

\vspace{0.3em}
\noindent\textbf{Trident~\cite{trident}:} Trident detects attacks with U-Net-style autoencoders over flow-level features. We instantiate it as a binary (benign vs.\ attack) detector: a single fully connected U-Net-style autoencoder compresses Trident's $106$ flow features through encoder layers of width $256$, $128$, and $64$ into a linear $32$-dimensional bottleneck, reconstructs them via a symmetric decoder with additive skip connections, and feeds the bottleneck to a benign-vs-attack classification head, trained jointly on the reconstruction and classification losses. Unlike Kitsune's ensemble, this model has a single bottleneck, so we take its activations directly as $\mathbf{z} \in \mathbb{R}^{32}$ without aggregation. Because Trident's features describe flows rather than packets, we re-extract them at every packet as a cumulative prefix snapshot, summarizing the flow from its first packet up to and including the current one, and encode each snapshot with the frozen encoder and the training-time feature scaler. Each packet thus receives its own latent vector, reflecting the state of its flow at that packet, rather than a single flow embedding shared by all of the flow's packets.

\vspace{0.3em}
\noindent\textbf{Lucid~\cite{lucid}:} Lucid is a CNN-based architecture consisting of convolutional, max-pooling, flatten, and fully connected layers that classifies flow fragments of up to $n$ packets collected within a time window $t$. We extract the output of the max-pooling layer, i.e., after the Conv2D and ReLU layers and before the fully connected layer, which is analogous to the \texttt{pool5} layer in~\cite{gupta2016cross} and captures mid-level semantic features optimal for supervision transfer. Each of the $k = 64$ filters spans $h = 3$ consecutive packets across all per-packet features, and the pooling size $m = n - h + 1 = 98$ covers every filter position, so the pooled output is a $64$-dimensional vector holding each filter's maximum activation over the fragment. Every packet belongs to exactly one fragment and receives that fragment's vector as its latent representation. The Lucid model was trained using the hyperparameter settings recommended in the original paper~\cite{lucid}.

\vspace{0.3em}
\noindent\textbf{KnowML~\cite{guo2026knowml}:} KnowML describes each packet with $214$ features. The KnowML teacher is a denoising autoencoder over these features with architecture $214 \rightarrow 123 \rightarrow 32 \rightarrow 123 \rightarrow 214$ (ReLU hidden layers), trained to reconstruct benign packets from Gaussian-corrupted inputs. We extract the $32$-dimensional bottleneck activations, computed on the uncorrupted input. As both the features and the model operate on individual packets, no aggregation or broadcasting is required, and each packet receives its own latent vector $\mathbf{z} \in \mathbb{R}^{32}$.

\section{Signature Flow Details}\label{app:signature_flow}
We extract the following types of signature flows, detailed break down is provided in~\autoref{tab:feature_space}. \newline
\vspace{0.3em}
\noindent\textbf{Flow Characteristics.}  These features capture general flow properties: (1) flow state (established or not), (2) flow endpoints and protocols (e.g., IP addresses, ports, transport and application-layer protocol), and (3) aggregate metrics such as flow age, total payload size, and packet count. The state is encoded as a binary variable (1 if established, 0 otherwise) and maps directly to the \texttt{flow:established} keyword; size and count metrics are represented as integers, and flow age as a real-valued number of seconds.

\begin{table*}[t!]
\centering
\caption{Signature Flow break down. Each base feature is computed at three aggregation scopes: per-flow (\texttt{\_h\_h}, over the flow's lifetime so far), per-source IP (\texttt{\_src}), and per-destination IP (\texttt{\_dst}).}
\label{tab:feature_space}
\small
\renewcommand{\arraystretch}{1.15}
\setlength{\tabcolsep}{5pt}

\scalebox{0.9}{%
\begin{tabular}{@{} p{0.30\textwidth} p{0.10\textwidth} p{0.56\textwidth} @{}}
\toprule
\textbf{Feature} & \textbf{Type} & \textbf{Description / Rule Mapping} \\
\midrule

\multicolumn{3}{@{}l}{\textbf{Flow Characteristics}} \\[3pt]
\quad \texttt{flow\_id}            & Categorical & Aggregation key: Suricata flow ID (\texttt{\_h\_h}) or hashed IP address (\texttt{\_src}, \texttt{\_dst}) \\
\quad \texttt{src\_ip}, \texttt{dst\_ip} & Categorical & Source and destination IP addresses \\
\quad \texttt{src\_port}, \texttt{dst\_port} & Categorical & Source and destination port numbers \\
\quad \texttt{protocol}            & Categorical & Transport protocol (TCP/UDP/ICMP); maps to \texttt{proto} \\
\quad \texttt{dsize}               & Discrete    & Total payload bytes in the aggregation window; the rule's \texttt{dsize} is set from per-packet payload lengths \\
\quad \texttt{pcap\_packet\_num}   & Discrete    & Packet ordinal in the pcap trace \\
\quad \texttt{established}         & Binary      & 1 if established, 0 otherwise; maps to \texttt{flow:established} \\
\quad \texttt{flow\_age}           & Continuous  & Seconds since the flow's first packet (\texttt{\_h\_h}) or since the current window opened (\texttt{\_src}, \texttt{\_dst}); sets the threshold \texttt{seconds} \\
\quad \texttt{app\_proto}          & Categorical & Application-layer protocol detected by Suricata \\
\quad \texttt{tshark\_protocol}    & Categorical & Protocol decoded by tshark dissector \\
\quad \texttt{total\_packets\_*}   & Disc./Cont. & Packet count and rate in the aggregation window \\[2pt]

\midrule
\multicolumn{3}{@{}l}{\textbf{Threshold Features} } \\[3pt]
\quad \texttt{tcp\_pps}            & Continuous  & TCP packets/s; maps to \texttt{threshold: type threshold, count \textit{n}, seconds 1} \\
\quad \texttt{http\_pps}           & Continuous  & HTTP packets/s \\
\quad \texttt{ssh\_pps}            & Continuous  & SSH packets/s \\
\quad \texttt{udp\_pps}            & Continuous  & UDP packets/s \\
\quad \texttt{mqtt\_pps}           & Continuous  & MQTT packets/s \\
\quad \texttt{tcp\_\{syn,..,ecn\}\_*} & Disc./Cont. & Count and rate of each TCP flag (SYN, ACK, RST, FIN, PSH, URG, CWR, ECE); e.g., \texttt{tcp\_syn\_rate} $\to$ \texttt{flags:S; threshold} \\
\quad \texttt{dsize\_0\_count}     & Discrete    & Packets without payload \\[2pt]

\midrule
\multicolumn{3}{@{}l}{\textbf{Protocol-Specific Fields} } \\[3pt]
\quad \texttt{icmp\_type\_\textit{n}\_\textit{name}\_*} & Disc./Cont. & Count and rate of each ICMP type ($n$\,=\,0, 3--5, 8--18; e.g., 0\,=\,Echo Reply, 8\,=\,Echo Request); maps to \texttt{itype:\textit{n}} \\
\quad \texttt{icmp\_code\_\textit{n}\_\textit{name}\_*} & Disc./Cont. & Count and rate of each ICMP code ($n$\,=\,0--15; e.g., 3\,=\,Port Unreachable); maps to \texttt{icode:\textit{n}} \\
\quad \texttt{ip\_fragbits\_\{rf,df,mf\}\_*} & Disc./Cont. & Count and rate of packets with each IP fragment flag set (Reserved, Don't Fragment, More Fragments); maps to \texttt{fragbits:\{R,D,M\}} \\
\quad \texttt{tcp\_keep\_alive\_count} & Discrete & TCP keep-alive packets (no Suricata keyword) \\
\quad \texttt{tcp\_window\_size}   & Discrete    & Largest TCP window size in the aggregation window \\
\quad \texttt{http\_\{GET,..,TRACE\}\_*} & Disc./Cont. & Count and rate of each HTTP request method (9 methods); maps to \texttt{http.method} \\
\quad \texttt{ssh\_code\_\textit{n}\_*} & Disc./Cont. & Count and rate of each SSH message type code (207 codes) \\
\quad \texttt{ftp\_request\_\textit{cmd}\_*} & Disc./Cont. & Count and rate of each FTP command (59 commands); maps to \texttt{ftp.command} \\
\quad \texttt{ftp\_response\_\textit{n}\_*} & Disc./Cont. & Count and rate of each FTP response status code (47 codes) \\
\quad \texttt{mqtt\_\textit{type}\_*} & Disc./Cont. & Count and rate of each MQTT message type (15 types); maps to \texttt{mqtt.type} \\[2pt]

\bottomrule
\end{tabular}%
}
\end{table*}

\vspace{0.3em}
\noindent\textbf{Threshold Features.} These features represent counts of a given field type within the aggregation window of each scope: the flow's lifetime so far for \texttt{\_h\_h}, and a \SI{60}{\second} tumbling window for \texttt{\_src} and \texttt{\_dst}. Each follows the format \texttt{<type>\_count}, typically paired with a rate \texttt{<type>\_rate} (the count divided by the elapsed window time); for instance, \texttt{tcp\_syn\_count\_src:50} indicates 50 SYN packets from one source IP within the current window and maps to a threshold rule with corresponding \texttt{count}, \texttt{seconds}, and \texttt{track} parameters.

\vspace{0.3em}
\noindent\textbf{Protocol-Specific Fields.} These features encode protocol-dependent fields e.g., ICMP, IP, TCP, HTTP, SSH, FTP, and MQTT. Each field value is expanded into a pair of features: a \emph{discrete} count and a \emph{continuous} rate of the packets carrying that value. For example, the feature \texttt{icmp\_type\_8\_echo\_request\_count} counts ICMP echo requests. This maps directly to the corresponding rule definition \texttt{protocol: icmp; itype: 8;} (match traffic with \texttt{icmp} type 8).

\section{Datasets Details}\label{app:dataset_split_detail}
For each dataset and category, we employ a temporal split to preserve the chronological ordering of network traffic, which is critical for realistic evaluation. Packets are ordered by capture time, and the specified number of packets are sequentially assigned to the training, validation, and evaluation sets.

 To ensure computational feasibility while maintaining representative attack coverage, we apply a sampling strategy for large attack families. When 10\% of samples for an attack family exceeds 200,000 packets, we limit the sample size to 200,000. This threshold was chosen to balance memory constraints with semantic completeness of attacks for empirical analysis. Upon analysis we found that $\approx$200,000 packets sufficiently capture all attack semantics across different attack categories. For instance, malware without a flooding step stays below the cap e.g., Torii (50,000 packets) and Hakai (24,000 packets) each span 24 hours of traffic. For malware with a rate-based attack step, the cap covers 0.5 to 2 hours of traffic (e.g., Linux Mirai and Gafgyt), while for rate-based attacks it holds $\approx$180,000 distinct attack connections (e.g., DDoS TCP Flood). All evaluated attack types are listed in~\autoref{tab:dataset_grouping}, and the total number of samples used for evaluation is summarized in~\autoref{tab:total_samples}.

\begin{table}[t!]
\centering
\caption{Breakdown of attack captures in each category.}
\label{tab:dataset_grouping}
\setlength{\tabcolsep}{10pt}
\renewcommand{\arraystretch}{1.2}
\scalebox{0.7}{
\begin{tabular}{lll}
\toprule
\textbf{Type} & \textbf{Category} & \textbf{Dataset} \\
\midrule
SSH Patator & Brute Force & CIC-IDS2017 \\
FTP Patator & Brute Force & CIC-IDS2017 \\
Dictionary Brute Force & Brute Force & CICIoT2023 \\
\midrule
DoS Hulk & Volumetric DoS/DDoS & CIC-IDS2017 \\
DoS MQTT Connect Flood & Volumetric DoS/DDoS & DataSense-IIoT-25 \\
DoS MQTT Publish Flood & Volumetric DoS/DDoS & DataSense-IIoT-25 \\
DoS ICMP Fragmentation Flood & Volumetric DoS/DDoS & DataSense-IIoT-25 \\
DoS HTTP & Volumetric DoS/DDoS & CICIoT2023 \\
DoS SYN & Volumetric DoS/DDoS & CICIoT2023 \\
DoS TCP & Volumetric DoS/DDoS & CICIoT2023 \\
DoS UDP & Volumetric DoS/DDoS & CICIoT2023 \\
DDoS LOIC HTTP and Botnet & Volumetric DoS/DDoS & CIC-IDS2017 \\
DDoS MQTT Connect Flood & Volumetric DoS/DDoS & DataSense-IIoT-25 \\
DDoS MQTT Publish Flood & Volumetric DoS/DDoS & DataSense-IIoT-25 \\
DDoS ICMP Fragmentation Flood & Volumetric DoS/DDoS & DataSense-IIoT-25 \\
DDoS HTTP & Volumetric DoS/DDoS & CICIoT2023 \\
DDoS SYN & Volumetric DoS/DDoS & CICIoT2023 \\
DDoS TCP & Volumetric DoS/DDoS & CICIoT2023 \\
DDoS ICMP & Volumetric DoS/DDoS & CICIoT2023 \\
DDoS UDP & Volumetric DoS/DDoS & CICIoT2023 \\
DDoS UDP Fragmentation & Volumetric DoS/DDoS & CICIoT2023 \\
DDoS Synonymous IP & Volumetric DoS/DDoS & CICIoT2023 \\
DDoS ACK Fragmentation & Volumetric DoS/DDoS & CICIoT2023 \\
DDoS PSH-ACK & Volumetric DoS/DDoS & CICIoT2023 \\
DDoS RST-FIN & Volumetric DoS/DDoS & CICIoT2023 \\
\midrule
DoS GoldenEye & Non-Throughput (NT) & CIC-IDS2017 \\
DoS Slowhttptest & Non-Throughput (NT) & CIC-IDS2017 \\
DoS Slowloris & Non-Throughput (NT) & CIC-IDS2017 \\
DDoS Slowloris & Non-Throughput (NT) & CICIoT2023 \\
\midrule
Gafgyt & Botnet & Aposemat IoT-23 \\
Mirai & Botnet & Aposemat IoT-23 \\
Kenjiro & Botnet & Aposemat IoT-23 \\
Linux Mirai & Botnet & Aposemat IoT-23 \\
Mirai GREETH & Botnet & CICIoT2023 \\
Mirai GREIP & Botnet & CICIoT2023 \\
Mirai UDPPlain & Botnet & CICIoT2023 \\
\midrule
Hide and Seek & Malware C\&C & Aposemat IoT-23 \\
IRCBot & Malware C\&C & Aposemat IoT-23 \\
Linux Hajime & Malware C\&C & Aposemat IoT-23 \\
Torii & Malware C\&C & Aposemat IoT-23 \\
Okiru & Malware C\&C & Aposemat IoT-23 \\
Hakai & Malware C\&C & Aposemat IoT-23 \\
Muhstik & Malware C\&C & Aposemat IoT-23 \\
\bottomrule
\end{tabular}
}
\end{table}

\begin{table}[h!]
  \centering
  \caption{\textbf{Total sampled data for benign and attack across evaluated datasets.}}
  \label{tab:total_samples}
  \scalebox{0.9}{%
    \begin{tabular}{lrr}
      \toprule
      \textbf{Dataset} &
      \makecell{\textbf{Total Sampled}\\\textbf{Benign}} &
      \makecell{\textbf{Total Sampled}\\\textbf{Attack}} \\
      \midrule
      CIC-IDS2017     & 1,170,997 & 1,361,530 \\
      CICIoT2023      & 1,110,270 & 3,733,138 \\
      Aposemat IoT-23 &   669,444 & 1,907,765 \\
      DataSense-IIoT-25     &   258,811 & 1,065,159 \\
      \bottomrule
    \end{tabular}%
  }
\end{table}

\providecommand{\projectTitle}{QuickSign}
\providecommand{\qstat}[3]{\makecell{$#1$\\{\scriptsize$[#2,#3]$}}}
\providecommand{\qbest}[3]{\makecell{$\mathbf{#1}$\\{\scriptsize$[#2,#3]$}}}

\section{Rule Effectiveness}\label{app:more_rule_eff_exp}
For transparency, \autoref{tab:rule_effectivness_nofilter} reports rule effectiveness on all captures, including those where the NNIDS detects no attack traffic (Recall of 0). We exclude these captures from the main text because rule effectiveness measures whether \projectTitle triggers on \textbf{the same traffic} as the NNIDS, i.e., whether it misses any attack the NNIDS detects. On a capture the NNIDS misses, there is no detection to reproduce and the NNIDS scores 0 by construction, while every correct alert counts for \projectTitle, an unfair advantage. 

Only Kitsune and KnowML change; Trident and Lucid detect every capture, so their results are identical. For Kitsune, the table adds the Brute Force category (3 captures, `--' in Table 1, main text), where the NNIDS scores 0.00\% Precision and Recall and \projectTitle reaches 88.41\% and 57.19\%, plus one capture each in NT and Malware C\&C. The aggregate Precision drops from 98.19\% to 77.59\% for the NNIDS and from 99.26\% to 96.08\% for \projectTitle, and the aggregate Recall from 96.42\% to 74.53\% and from 99.99\% to 91.15\%, widening the lead of \projectTitle. For KnowML, the table adds three captures (one each in Volumetric DoS/DDoS, Botnet and Malware C\&C), and the aggregate values change by at most 0.06\% (NNIDS: Precision 87.66\% unchanged, Recall 90.43\% $\rightarrow$ 90.42\%; \projectTitle: Precision 98.42\% $\rightarrow$ 98.48\%, Recall 99.47\% $\rightarrow$ 99.48\%).

\begin{table*}[t]
\centering
\caption{\textbf{Rule effectiveness (\%).}
Comparison of the traffic triggered by NNIDS and \projectTitle.
Precision and Recall are reported as macro medians over all captures, with $[\min,\max]$ on the line below.
Last row averages the category medians of each column over all categories.
No.~Alerts reports the NNIDS alert count and the Suricata rule alert counts
in raw/unique format.
Better medians (including ties) and unique Suricata alert counts are bold.}
\label{tab:rule_effectivness_nofilter}

\begingroup
\footnotesize
\setlength{\tabcolsep}{1.5pt}
\renewcommand{\arraystretch}{1.10}
\setlength{\aboverulesep}{0pt}
\setlength{\belowrulesep}{0pt}
\setlength{\extrarowheight}{2pt}

\resizebox{\textwidth}{!}{%
\begin{tabular}{@{}l@{\hspace{6pt}}lcc!{\hspace{2.5pt}\vline\hspace{2.5pt}}cc!{\hspace{2.5pt}\vline\hspace{2.5pt}}cc!{\hspace{2.5pt}\vline\hspace{2.5pt}}cc@{}}
\toprule
\textbf{Category} & \textbf{Metric}
& \multicolumn{2}{c!{\hspace{2.5pt}\vline\hspace{2.5pt}}}{\makecell{\textbf{Kitsune}\\(Packet-level)}}
& \multicolumn{2}{c!{\hspace{2.5pt}\vline\hspace{2.5pt}}}{\makecell{\textbf{KnowML}\\(Packet-level)}}
& \multicolumn{2}{c!{\hspace{2.5pt}\vline\hspace{2.5pt}}}{\makecell{\textbf{Trident}\\(Flow-level)}}
& \multicolumn{2}{c}{\makecell{\textbf{Lucid}\\(Window-level)}} \\

\cmidrule(lr){3-4}
\cmidrule(lr){5-6}
\cmidrule(lr){7-8}
\cmidrule(lr){9-10}

& & \textbf{NNIDS} & \textbf{QS}
  & \textbf{NNIDS} & \textbf{QS}
  & \textbf{NNIDS} & \textbf{QS}
  & \textbf{NNIDS} & \textbf{QS} \\
\midrule

Brute Force & Precision
& \qstat{0.00}{0.00}{0.00} & \qbest{88.41}{77.97}{89.94}
& \qstat{55.69}{3.48}{77.53} & \qbest{93.75}{80.98}{94.09}
& \qbest{28.97}{0.37}{39.95} & \qstat{17.05}{0.00}{57.63}
& \qstat{35.98}{1.02}{39.36} & \qbest{95.01}{62.12}{99.12} \\

& Recall
& \qstat{0.00}{0.00}{0.00} & \qbest{57.19}{40.96}{100.00}
& \qstat{52.18}{4.87}{87.17} & \qbest{99.98}{55.30}{100.00}
& \qbest{100.00}{100.00}{100.00} & \qstat{55.30}{0.00}{91.99}
& \qbest{100.00}{100.00}{100.00} & \qstat{88.85}{57.19}{99.79} \\

& No.~Alerts
& $59.4\mathrm{K}$ & $5.62\mathrm{K}/\mathbf{437}$
& $11.8\mathrm{K}$ & $8.24\mathrm{K}/\mathbf{312}$
& $284\mathrm{K}$ & $17.2\mathrm{K}/\mathbf{528}$
& $154\mathrm{K}$ & $21.1\mathrm{K}/\mathbf{232}$ \\[4pt]

\makecell[tl]{Volumetric\\DoS/DDoS} & Precision
& \qstat{99.90}{97.89}{99.99} & \qbest{99.99}{99.83}{100.00}
& \qstat{99.93}{0.00}{100.00} & \qbest{99.98}{98.91}{100.00}
& \qstat{99.95}{97.89}{100.00} & \qbest{99.99}{99.73}{100.00}
& \qstat{99.78}{97.66}{100.00} & \qbest{99.98}{98.94}{100.00} \\

& Recall
& \qbest{100.00}{98.74}{100.00} & \qstat{99.98}{98.70}{100.00}
& \qstat{99.96}{0.00}{100.00} & \qbest{99.99}{90.18}{100.00}
& \qbest{99.99}{99.55}{100.00} & \qstat{99.95}{84.12}{100.00}
& \qbest{99.99}{39.21}{100.00} & \qbest{99.99}{98.74}{100.00} \\

& No.~Alerts
& $3.99\mathrm{M}$ & $3.78\mathrm{M}/\mathbf{1.01K}$
& $2.82\mathrm{M}$ & $3.29\mathrm{M}/\mathbf{991}$
& $4.08\mathrm{M}$ & $3.07\mathrm{M}/\mathbf{952}$
& $3.86\mathrm{M}$ & $4.21\mathrm{M}/\mathbf{1.35K}$ \\[4pt]

NT & Precision
& \qstat{89.00}{0.00}{97.60} & \qbest{92.55}{87.60}{100.00}
& \qstat{82.81}{72.51}{99.77} & \qbest{99.24}{98.35}{99.94}
& \qstat{52.12}{27.63}{99.35} & \qbest{86.01}{74.07}{99.70}
& \qstat{40.94}{22.09}{98.76} & \qbest{99.48}{99.16}{99.78} \\

& Recall
& \qstat{72.72}{0.00}{100.00} & \qbest{98.61}{97.05}{100.00}
& \qbest{100.00}{98.80}{100.00} & \qstat{97.43}{59.72}{100.00}
& \qbest{100.00}{98.14}{100.00} & \qstat{99.79}{64.67}{100.00}
& \qbest{100.00}{100.00}{100.00} & \qstat{94.05}{79.02}{100.00} \\

& No.~Alerts
& $186\mathrm{K}$ & $345\mathrm{K}/\mathbf{726}$
& $184\mathrm{K}$ & $176\mathrm{K}/\mathbf{303}$
& $451\mathrm{K}$ & $154\mathrm{K}/\mathbf{993}$
& $540\mathrm{K}$ & $938\mathrm{K}/\mathbf{213}$ \\[4pt]

Botnet & Precision
& \qstat{99.91}{83.21}{100.00} & \qbest{99.95}{99.29}{99.98}
& \qbest{99.99}{0.00}{100.00} & \qstat{99.96}{99.45}{99.98}
& \qstat{99.91}{99.66}{99.98} & \qbest{99.96}{99.42}{99.98}
& \qstat{99.83}{99.51}{100.00} & \qbest{99.94}{99.33}{99.97} \\

& Recall
& \qstat{99.99}{99.85}{100.00} & \qbest{100.00}{99.87}{100.00}
& \qbest{100.00}{0.00}{100.00} & \qstat{99.99}{99.86}{100.00}
& \qbest{100.00}{99.98}{100.00} & \qstat{99.98}{73.68}{100.00}
& \qbest{100.00}{99.98}{100.00} & \qstat{99.98}{82.97}{100.00} \\

& No.~Alerts
& $1.37\mathrm{M}$ & $616\mathrm{K}/\mathbf{200}$
& $621\mathrm{K}$ & $343\mathrm{K}/\mathbf{176}$
& $1.38\mathrm{M}$ & $464\mathrm{K}/\mathbf{158}$
& $1.38\mathrm{M}$ & $344\mathrm{K}/\mathbf{234}$ \\[4pt]

Malware C\&C & Precision
& \qstat{99.12}{0.00}{99.97} & \qbest{99.49}{73.97}{99.97}
& \qbest{99.87}{0.00}{99.98} & \qstat{99.48}{73.97}{99.99}
& \qbest{99.96}{92.24}{99.98} & \qstat{99.80}{0.00}{99.99}
& \qbest{99.97}{95.18}{100.00} & \qstat{99.63}{81.46}{99.97} \\

& Recall
& \qstat{99.96}{0.00}{100.00} & \qbest{100.00}{95.40}{100.00}
& \qstat{99.99}{0.00}{100.00} & \qbest{100.00}{95.40}{100.00}
& \qbest{100.00}{100.00}{100.00} & \qstat{98.30}{0.00}{100.00}
& \qbest{100.00}{79.68}{100.00} & \qbest{100.00}{95.40}{100.00} \\

& No.~Alerts
& $693\mathrm{K}$ & $1.49\mathrm{M}/\mathbf{367}$
& $256\mathrm{K}$ & $988\mathrm{K}/\mathbf{392}$
& $1.03\mathrm{M}$ & $740\mathrm{K}/\mathbf{192}$
& $977\mathrm{K}$ & $266\mathrm{K}/\mathbf{404}$ \\

\midrule

\makecell[tl]{Average} & Precision
& $77.59$ & $\mathbf{96.08}$
& $87.66$ & $\mathbf{98.48}$
& $76.18$ & $\mathbf{80.56}$
& $75.30$ & $\mathbf{98.81}$ \\

& Recall
& $74.53$ & $\mathbf{91.15}$
& $90.42$ & $\mathbf{99.48}$
& $\mathbf{100.00}$ & $90.66$
& $\mathbf{100.00}$ & $96.57$ \\

\bottomrule
\end{tabular}%
}
\endgroup
\end{table*}

\end{document}